\documentclass[11pt]{article}
\usepackage{amsmath,amssymb,amsthm,mathtools,enumitem}
\usepackage{thm-restate}
\usepackage{authblk, stackengine, tikz, algpseudocode, capt-of}
\usepackage{varwidth, sectsty}
\usepackage[utf8]{inputenc}
\usepackage{hyperref}
\usepackage[capitalize]{cleveref}
\usepackage{xcolor}
\usepackage[ruled]{algorithm2e}
\usepackage{ifsym}

\newcommand{\supp}{\operatorname{supp}}

\DeclareMathOperator*{\Ex}{\mathbb{E}}

\newcommand{\LPi}{\operatorname{LP}_i}
\newcommand{\Sim}{\operatorname{SimBids}}

\newcommand{\argmax}{\operatorname{argmax}}

\newcommand{\MMS}{\operatorname{MMS}}
\newcommand{\deq}{\overset{d}{=}}

\newtheorem{theorem}{Theorem}

\newtheorem{lemma}{Lemma}
\newtheorem{claim}{Claim}
\newtheorem{subclaim}{Subclaim}

\title{Constant-factor Maximin Share Allocations over Subadditive Valuations}
\author{Rian Neogi\thanks{University of Waterloo, \texttt{rneogi@uwaterloo.ca}}}
\author{Kanstantsin Pashkovich\thanks{University of Waterloo, \texttt{kpashkovich@uwaterloo.ca}}}
\author{Chaitanya Swamy\thanks{University of Waterloo, \texttt{cswamy@uwaterloo.ca}}}
\affil{}
\date{}

\begin{document}

\maketitle

\begin{abstract}
We consider the maximin share fairness notion for indivisible goods.
A set of $m$ items is to be allocated to $n$ players.
A player's maximin share is the maximum, over all partitions of the items into $n$ bundles, of the minimum value of a bundle in the partition.
Allocations that give each player a constant fraction of her maximin share are known to exist when players have additive, submodular, and XOS valuations.
However, it was still open whether there exist constant-approximate maximin share allocations when players have subadditive valuations over the goods.
In this work, we resolve this question affirmatively.
Our main result is that 9-approximate maximin share allocations exist for subadditive valuations. Furthermore, we provide an algorithm that computes a 271-approximate maximin share allocation for subadditive valuations, and runs in polynomial time when given demand oracle access to the valuations.

Our techniques involve constructing two allocations. One allocation is based upon the construction of mirroring bids, introduced in [MacRury et al.,  SODA 2027]. The second allocation is constructed by a local search method, inspired by the work of [Ghodsi et al., EC 2018] for XOS valuations.
Our constructions have the property that every player obtains a constant fraction of her maximin share in at least one of these two allocations.
From the work of [Feige, EC 2026], this implies the existence of a single allocation in which every player gets a constant fraction of her maximin share.
\end{abstract}

\section{Introduction}\label{sec:intro}
We study the fair allocation of indivisible goods.
Let $M$ be a set of indivisible goods and let $N=\{1,\ldots,n\}$ be a set of players. 
Each player $i \in N$ has a valuation function $v_i:2^M\to\mathbb{R}_+$. 
The \emph{maximin share} (MMS) of player $i$ is defined to be
\[
 \MMS^n_i=\max_{(P_1,\ldots,P_n)\text{ partition of }M}\ \min_{\ell\in[n]} v_i(P_\ell).
\]
The motivation of MMS as a fairness notion comes from the following cut-and-choose protocol: A player $i$ is designated to be the \emph{cutter}, and is tasked to divide the items into $n$ parts.
Each of the other $n-1$ players then chooses parts that they prefer, leaving player $i$ to take the final part.
The MMS value of a player is the worst-case value she can guarantee for herself under the cut-and-choose procedure when she is the cutter.
This notion of fairness was originally introduced in \cite{budish2011combinatorial}, and has since been widely studied.
An allocation that gives every player her MMS value need not exist~\cite{procaccia2014fair,ezra2026impossibility}. Thus, work has focused on constructing approximate MMS allocations. We say an allocation $(A_1,\ldots,A_n)$ is $\alpha $-MMS (or $\alpha$-approximate MMS) if $v_i(A_i)\ge \alpha \MMS^n_i$ for all players $i \in N$.

We study this problem when players' valuations are \emph{complement-free}.
Complement-free valuations provide one of the most general settings in which meaningful positive results can be expected. Allowing complementarities often leads to strong impossibility results~\cite{chen2022fairgraphical}.
Specifically, we study the case when players' valuations are subadditive. A set function $v:2^M\to \mathbb{R}_+$ is said to be \emph{subadditive} if $v(S)+v(T)\ge v(S\cup T)$ holds for all $S,T \subseteq M$.
Subadditive valuations lie at the top of the complement-free hierarchy:
\[\text{additive } \subset \text{ submodular } \subset \text{ XOS } \subset \text{ subadditive}\]
The existence of $\Omega (1)$-MMS allocations over the subclasses of additive, submodular, and XOS valuations is known. However, the question of whether there exist $\Omega (1)$-MMS allocations when players have subadditive valuations over the items has been open.
We resolve this question affirmatively, and prove the existence of a $\frac{1}{9}$-MMS allocation when players' valuations are subadditive.
Our main result is the following.


\begin{restatable}{theorem}{MMSExistenceTheorem}\label{thm:MMS_existence}
Subadditive valuations admit $\frac{1}{9}$-MMS allocations.
\end{restatable}

Furthermore, we provide an algorithm that computes an $O(1)$-MMS allocation, and runs in polynomial time when given demand oracle access to the valuations.

\begin{restatable}{theorem}{MMSPolytimeTheorem}\label{thm:MMS_polytime}
There is a randomized algorithm that computes a $\frac{1}{271}$-MMS allocation. Furthermore, when given demand oracle access to $v_1,\ldots,v_n$, the algorithm's expected running time is polynomial in $n,m$.
\end{restatable}

The above theorem gives a `Las Vegas' randomized algorithm, i.e. one whose running time is polynomial in expectation, but upon termination always outputs an $O(1)$-MMS allocation. We remark that, using standard techniques, one can easily modify the algorithm to be `Monte Carlo': one that terminates in polynomial time with probability 1, and outputs an $O(1)$-MMS allocation with high probability. We have not attempted to optimize the constant in \Cref{thm:MMS_polytime} and instead prioritized simplicity of exposition.


\subsection{Technical Overview}\label{sec:technical_overview}


For every player $i$, let $\mathcal{P}_i$ denote the collection of parts in her optimal MMS partition. 
Furthermore, let $\mathcal{T}_i=\{T\subseteq M:v_i(T)\ge 2\MMS^n_i/3\}$.
Consider the following LP and its dual.
\[
\begin{array}{@{}c@{\qquad}|@{\qquad}c@{}}
\begin{aligned}
 \max\quad &\sum_{T\in \mathcal{T}_i}\beta_T\\
 \text{s.t.}\quad &\sum_{\substack{T\in \mathcal{T}_i\\e\in T}}\beta_T\le1, \quad \forall  e\in M \\ 
 &\beta\ge  0
\end{aligned}
&
\begin{aligned}
 \min\quad &p(M)\\
 \text{s.t.}\quad &p(T)\ge 1,\quad \forall T\in\mathcal{T}_i\\
	& p \ge 0
\end{aligned}
\end{array}
\]

The LP aims to find a collection of sets in $\mathcal{T}_i$ that are fractionally disjoint.
We can view the optimal value of the LP as a measure of how subadditive player $i$'s valuation is.
If the value of the LP is large, then one can find a large number of fractionally disjoint sets, each of which has large value. We can think of this as saying that the valuation $v_i$ is highly subadditive.
On the other hand, if $v_i$ is not highly subadditive, then the dual of the LP provides a certificate of the lack of subadditivity, or rather, the `XOS-like' behaviour of $v_i$.
This witness is given by a price vector $p \in \mathbb{R}^M_+$ with $p(M)$ small such that the price of every set in $\mathcal{T}_i$ is at least 1.
Note that $p$ has the following property: If $P$ is a part of player $i$'s optimal MMS partition, and if $T \subseteq P$ then $p(T)<1$ implies that $v_i(T)< \frac{2}{3}\MMS_i^n$ and so $v_i(P\setminus T)\ge v_i(P)-v_i(T)\ge \frac{1}{3}\MMS_i^n$.
Note that if $v_i$ were an XOS function, there would exist supporting prices $q \in \mathbb{R}^P_+$ such that $q(P)=v_i(P)$ and $q(T)\le v_i(T)$ for all $T \subseteq P$. Then one would have a qualitatively similar implication: if $q(T)<\frac{2}{3}\MMS^n_i$ then $v_i(P\setminus T)\ge q(P\setminus T) = q(P)-q(T) \ge \frac{1}{3}\MMS^n_i$.
Thus, the dual prices $p$ behave as a certificate that witnesses the `XOS-like' behaviour of $v_i$.

Given this, our goal will be to create a `win-win' scenario: if $v_i$ is highly subadditive for some player $i$ (where the measure of subadditivity is given by the LP value), then there are several small sets of high value, and so intuitively it should be easier to give player $i$ a valuable set of items.
On the other hand, if $v_i$ is not highly subadditive, then the dual prices give us a certificate of the valuation's `XOS-like' behaviour, and the plan then is to use prior work on MMS allocations for XOS functions to deal with this case.

Our techniques involve constructing two allocations. The first allocation is based upon the construction of `mutually mirroring' bids, first introduced in \cite{macrury2026efficient}. This allocation works well for players whose valuations are highly subadditive, but may fail for players whose valuations are not highly subadditive.
Over the players who are not satisfied with the first allocation, we compute a second allocation.
The second allocation is constructed by a local search method, inspired by the work of \cite{Ghodsi2017FairAO} for XOS valuations.

Our construction has the property that every player obtains a constant fraction of her maximin share in at least one of these two allocations. It then follows from the work of \cite{feige2025multi} that there is a single allocation in which every player gets a constant fraction of her maximin share.

\textbf{The first allocation.}
The first allocation we construct is based upon the mirroring ideas from \cite{neogi2024budget,neogi2025budget,macrury2026efficient,li2026toward}.
We first remark that the main difficulty of the MMS problem involves finding a single allocation $(A_1,\ldots,A_n)$ under which $v_i(A_i)\ge \Omega (1) \MMS^n_i$ holds simultaneously for all players $i$. This is also called an `ex-post' guarantee.
The weaker `ex-ante' guarantee, where one is interested in finding a distribution over allocations $(A_1,\ldots,A_n)$ under which $\mathbb{E}[v_i(A_i)]\ge \Omega(1)\MMS^n_i$, follows directly from existing algorithms to round the subadditive configuration LP, such as Feige's rounding algorithm~\cite{feige2006maximizing}.

We first sketch how this ex-ante guarantee is obtained, following the bidding-based presentation of Feige's algorithm in \cite{macrury2026efficient}.
Consider an auction where every player $i \in N$ submits a vector of bids $b_i \in \mathbb{Z}^M_+$ and each item goes to its highest bidder. 
That is, player $i$ gets the set of items $A_i = \{j \in M:b_{ij} > \max_{k\neq i }b_{k j}\}$.
Players may submit a distribution $\mathcal{B}_i$ over bid vectors, but the bids must satisfy the following item budget constraints: $\mathbb{E}_{b_i \sim \mathcal{B}_i}[b_{ij}]\le \frac{B}{n}$ for all $j \in M$.
How may the players strategize to ensure that they obtain a high value set $A_i$?
Fix a player $i \in N$ and fix the distributions $\mathcal{B}_{-i}=(\mathcal{B}_k)_{k \in N-\{i\} }$ used by the remaining players.
\cite{macrury2026efficient} propose the following \emph{mirroring protocol} that player $i$ can use: Player $i$ samples a set $T \sim \mathcal{P}_i$ uniformly from her optimal MMS partition, and takes independent samples $b'_k \sim \mathcal{B}_k, \forall k\neq i$ of the other players' bids.
Then player $i$ posts the bids $b_{i} \in \mathbb{Z}^M_+$ given as $b_{ij}=1+\max_{k \in N-\{i\} }b'_{kj}$ for $j \in T$ and $b_{ij}=0$ for $j \not\in T$.
It can be shown that the vector $b_i$ constructed this way satisfies the item budget constraints, provided that the samples from $\mathcal{B}_k$ do.
Upon playing these bids, player $i$ obtains the set of items $A_i = \{j \in T: 1+\max_{k\neq i} b'_{kj} > \max_{k\neq i} b_{kj}\} = \{j \in T: \max_{k\neq i}b'_{kj}\ge \max_{k\neq i}b_{kj}\}$.
Let $A'_i = \{j \in T:\max_{k\neq i}b_{kj}\ge \max_{k\neq i}b'_{kj}\}$.
Since $(\max_{k\neq i}b_{kj})_{j \in T}$ and $(\max_{k\neq i}b'_{kj})_{j \in T}$ are independent and identically distributed, it follows that $A_i$ is identically distributed to $A'_i$, and so $\mathbb{E}[v_i(A_i)]=\mathbb{E}[v_i(A_i')]$.
Furthermore, note that $A_i\cup A_i'=T$. By subadditivity, this tells us that $2\mathbb{E}[v_i(A_i)]=\mathbb{E}[v_i(A_i)+v_i(A_i')]\ge \mathbb{E}[v_i(T)]$ implying that $\mathbb{E}[v_i(A_i)]\ge \frac{1}{2}\MMS^n_i$.
Thus, if a player $i$ sets her bids according to the mirroring protocol applied to $\mathcal{B}_{-i}$, she gets an ex-ante $\frac{1}{2}$-approximate MMS guarantee in the resulting allocation.
From this it follows that if the players play according to a set of distributions $(\mathcal{B}_i)_{i \in N}$ where each $\mathcal{B}_i$ is obtained from using the mirroring protocol on $\mathcal{B}_{-i}$, then every player obtains an ex-ante $\frac{1}{2}$-MMS guarantee in the final (distribution of) allocations. The existence of such simultaneously mirroring distributions can be shown using a fixed-point argument.

Our goal now is to convert this ex-ante guarantee to an ex-post guarantee. That is, we wish to produce a single allocation $(A_1,\ldots,A_n)$ under which $v_i(A_i)\ge \Omega (1)\MMS^n_i$.
For this, \cite{macrury2026efficient} propose the following modification to the mirroring protocol: Instead of taking a single sample $b'_{k}$ from $\mathcal{B}_k$, one now takes a collection of $d$ samples $b^1_{k},\ldots,b^d_k \sim \mathcal{B}_k$, for all $k\neq i$, and sets $b_{ij}=1+\max_{k\neq i}\max_{\ell \in [d]}b^\ell_{kj}$ for $j \in T$ and $b_{ij}=0$ for $j \not\in T$.
The analysis in \cite{macrury2026efficient} (which in turn originally comes from \cite{Seddighin2025BeatingTL}) shows that modifying the mirroring protocol this way ensures that player $i$ has the following `high-probability' guarantee on the final allocation: with probability $\ge \frac{d}{d+1}$ we have $v_i(A_i)\ge \frac{1}{2}\MMS^n_i$.
If we could take $d\to \infty$, then every player $i$ gets a 1/2-MMS guarantee with probability tending to 1. However, increasing the number of samples $d$ carelessly could end up violating the item-budget constraints.

Our new modification is to use the packing LP value as a control on how many samples a player is allowed to take when applying her mirroring protocol. We modify the mirroring protocol to use a number of samples that is proportional to a player's packing LP value.
Roughly speaking, a player for which (\ref{lp1}) has high value has a large number of `fractionally disjoint' high value sets. Such a player can afford to take a large number of samples during her mirroring protocol without violating her item budget constraints, by sampling from this fractionally disjoint collection instead of sampling directly from her MMS partition.
Under this new mirroring protocol, we can show that a player's success probability is proportional to the number of samples a player is allowed to take, which in turn is proportional to the player's packing LP value.
This produces a distribution over allocations $(A_1,\ldots,A_n)$ for which every player with high LP value has a high probability of obtaining a $\frac{1}{2}$-MMS bundle, thus leaving behind a set of `unsatisfied' players whose packing LP values are low.
By duality, every such unsatisfied player has a dual certificate $p_i$ that witnesses the `XOS-like' behaviour of her valuation function.




\textbf{The second allocation.}
As explained before, the first allocation leaves behind a set of unsatisfied players, each of whom has a dual certificate $p_i$ that witnesses the `XOS-like' behaviour of her valuation function. Our plan is to now borrow from prior work on MMS allocations over XOS valuations to construct a second allocation that gives these players a constant fraction of their MMS.
The second allocation is constructed using a local search method, inspired by \cite{Ghodsi2017FairAO}, who use this technique to show a $\frac{1}{5}$-MMS allocation when the valuations are XOS.
We briefly sketch their main idea here. 
Let $(A_1,\ldots,A_n)$ be the current allocation.
Fix some player $i \in N$, and consider sampling a part $P \sim \mathcal{P}_i$ from player $i$'s optimal MMS partition uniformly at random, and giving all items in $P$ to player $i$. That is, we make the local move $A_i\gets A_i\cup P$ and $A_k\gets A_k\setminus P$ for all $k\neq i$.
Ghodsi et al. design a potential function $\Phi $ over the space of allocations. This potential function has the property that the expected value of $\Phi $ strictly increases under this local move whenever $v_i(A_i)<\frac{1}{5}\MMS^n_i$, where the expectation is over the random choice $P$.
Thus, at a potential maximizing allocation, it follows that every player $i$ gets a set $A_i$ with $v_i(A_i)\ge \frac{1}{5}\MMS_i^n$.

We use a similar local search procedure, where every player $i$ chooses a part $P_i \in \mathcal{P}_i$ and a subset $A_i \subseteq P_i$.
We use a potential $\Phi $ over the space of choices, with the property that the expected increase in $\Phi $ over the local moves is strictly positive whenever $p_i(P_i\setminus A_i)\ge 1$ holds, where $p_i$ are the dual prices for player $i$.
Thus, at a potential maximizing allocation, it follows that every player $i$ is assigned a pair $(P_i,A_i)$ with $p_i(P_i\setminus A_i)<1$.
As highlighted earlier, this implies that $v_i(A_i)\ge \frac{1}{3}\MMS^n_i$.


\textbf{Combining the two allocations.}
We say that a collection of sets $(A_1,\ldots,A_n)$ is a $d$-multiallocation if every item lies in at most $d$ of these sets.
The paper of \cite{feige2025multi} proves a multiallocation-to-allocation lemma: every $d$-multiallocation $(A_1,\ldots,A_n)$ can be converted into an allocation $(A_1',\ldots,A_n')$ such that $v_i(A_i')\ge v_i(A_i)/d - (d-1)v^i_{\max}/d$, where $v^i_{\max}=\max_{j \in M}v_i(\{j\} )$.
Using standard singleton item preprocessing, one can without loss of generality assume that the instance satisfies $v^i_{\max}\le \frac{1}{9}\MMS^n_i$ for all players $i$.
Now, considering the first and second allocations together gives us a 2-multiallocation $(Q_1,\ldots,Q_n)$ such that $v_i(Q_i)\ge \frac{1}{3}\MMS^n_i$ for all $i$.
Using the multiallocation-to-allocation lemma then gives us the existence of an allocation $(Q_1',\ldots,Q_n')$ satisfying the $\frac{1}{9}$-approximate MMS guarantee for every player.


\textbf{Polynomial time implementation.}
Using the same ideas from \cite{macrury2026efficient}, we can construct the first allocation in polynomial time.
Furthermore, the local search of the second allocation can also be implemented in polynomial time.
Thus, the primary bottlenecks in implementing the allocation in polynomial time are as follows: (1) One cannot compute the players' MMS values and their MMS partitions in polynomial time, (2) it is unclear how to solve the packing LP in polynomial time, even with demand oracles, and (3) there is no known polynomial time implementation of Feige's multiallocation-to-allocation lemma.

To fix (2), we replace the packing LP with an LP that optimizes over distributions with bounded marginals, maximizing the expected value of a set drawn from the distribution. This LP has been used earlier in the context of subadditive optimization~\cite{dutting2020log,neogi2025budget}.
Similar to the packing LP, the duals of this bounded marginals LP induce prices that certify the function's XOS-like behaviour. 
Furthermore, at marginals $\frac{1}{n}$, the value of the LP is an upper bound to the player's MMS value. We use this value as a proxy for the player's MMS value, and its corresponding primal solution as a proxy for the player's MMS partition. Thus, also fixing (1).
In order to deal with the final issue (3), we replace the multiallocation-to-allocation lemma with random sampling.
We start by splitting the item set into two parts $M_1,M_2$ where every item is placed into either part with probability 1/2 each.
We compute the first allocation over $M_1$, and the second allocation over $M_2$, and then return the union over the two allocations.
Using a concentration lemma for subadditive functions, one can show that the LP values are suitably controlled when restricting to the two parts. 
This in turn allows us to prove our guarantees for both the first and second allocations. 

\textbf{Statement on AI Use.}
The $\frac{1}{9}$-MMS existential result was obtained by ChatGPT 6.2 Astra.
We prompted the AI to see whether the `mutually mirroring' bids of \cite{macrury2026efficient} could be combined with the bidding dynamics ideas from \cite{birnbaum2011distributed,zhang2011proportional} and Shmoys-Tardos rounding~\cite{shmoys1993approximation} to obtain an $\Omega (1)$-MMS allocation for subadditive valuations.
Our interest in this approach was in turn due to an earlier result by ChatGPT 6.2 Astra obtaining a $\frac{1}{4}$-MMS allocation for XOS valuations using Shmoys-Tardos rounding along with ideas that originate from the Fisher market equilibria studied in \cite{birnbaum2011distributed,zhang2011proportional}.

The AI's initial $\frac{1}{9}$-MMS result used mutually mirroring bids along with ideas from \cite{birnbaum2011distributed,zhang2011proportional,shmoys1993approximation} and also \cite{Ghodsi2017FairAO}.
However, after distilling the key ideas, we were able to simplify things and realize that it suffices to combine the mutually mirroring bids from \cite{macrury2026efficient} with the local search ideas in \cite{Ghodsi2017FairAO}.
This led to the version of the proof that we present here. The writing was done by the authors, who take responsibility for its presentability and correctness.

The AI also found the subadditive concentration inequality in Appendix \ref{sec:subadd_conc} and its application in replacing the role of Feige's multiallocation to allocation lemma for the polynomial time implementation.
To our knowledge, this is a novel method for proving subadditive concentration inequalities via a reduction to cardinality bounds on $k$-wise $t$-intersecting set families.

\subsection{Related Work}

\textbf{Maximin Share Allocations.}
The use of maximin share as a fairness notion was first introduced in \cite{budish2011combinatorial}.
Even when players' valuations are additive, the existence of exact MMS allocations is not guaranteed~\cite{procaccia2014fair,ezra2026impossibility}.
Subsequently, there has been a lot of work in finding approximate MMS allocations for additive~\cite{GMT19,BM17,GT19a,AGST23,AG23,HKSS25,huang2026sevenninths}, submodular~\cite{BM17,Ghodsi2017FairAO,benuziahu2023submodular,CKKM23}, XOS~\cite{Ghodsi2017FairAO,seddighin2024improved,feige2025fair,li2026toward}, and subadditive~\cite{seddighin2024improved,feige2025concentration,Seddighin2025BeatingTL,li2026toward} valuation classes.
For additive valuations, the best known guarantee is 7/9 obtained by \cite{huang2026sevenninths}. For submodular valuations, the best known guarantee is 10/27 by the work of \cite{benuziahu2023submodular}.
For XOS valuations, \cite{Ghodsi2017FairAO} gave the first constant-factor MMS guarantee based on a local search argument. 
The current best guarantee is 5/16 by \cite{li2026toward}.
\cite{Ghodsi2017FairAO} also showed that there do not exist $(\frac{1}{2}+\epsilon )$-MMS allocations, for any $\epsilon >0$.
Interestingly, recent work has shown that when the number of agents is large, there exist $(1-\epsilon )$-MMS allocations over additive valuations, for arbitrarily small $\epsilon >0$~\cite{feige2026large}.

For subadditive valuations, \cite{seddighin2024improved} first gave an $O(\log n \log \log n)$-MMS guarantee. This was subsequently improved to $O(\log n)$ in \cite{feige2025concentration}.
The combined work of \cite{Seddighin2025BeatingTL} and \cite{feige2025multi} results in an $O(\log \log n)$-MMS allocation for subadditive valuations.
Recently, Li and Sun~\cite{li2026toward} improved upon these ideas and showed the existence of $O(\log ^* n)$-MMS allocations, where $\log ^* n$ is the iterated log function.
The primary idea in recent progress is to construct a collection of $\ell$ allocations, such that every player $i$ obtains a constant fraction of her MMS in at least one of these $\ell$ allocations. Then, using a result from \cite{feige2025multi}, one can convert this collection of allocations to a single allocation in which every player gets an $O(\ell)$-fraction of her MMS value.
The paper of \cite{Seddighin2025BeatingTL} achieves this for $\ell=O(\log \log n)$, which was later refined to $\ell=O(\log ^*n)$ in \cite{li2026toward}.
In our work, we construct two allocations, such that every player $i$ obtains a constant fraction of her MMS in at least one of these two allocations, thus obtaining a constant-factor guarantee.


\textbf{Mirroring and Bidding-based constructions.}
The idea of mirroring, in which a player copies the bids of other players, first appeared in \cite{Feldman2015SimultaneousAW,Bei2017WorstCaseMD} in the study of budget-feasible mechanisms and first/second price auctions over subadditive valuations.
Since then, the idea has found substantial use for subadditive allocation problems~\cite{neogi2024budget,neogi2025budget,correa2023constant,macrury2026efficient,li2026toward}.
The papers of \cite{neogi2024budget,neogi2025budget} study a two-player bidding game. Particularly, the paper of \cite{neogi2024budget} shows, using a minimax argument, that a player always has a distribution of bids that guarantees her a value of at least half the value of the entire set of items when bidding against a player with an identical budget.
The work of \cite{li2026toward} also uses a bidding-based allocation to obtain their $O(\log ^* n)$-MMS result, again using a minimax argument.
The paper of \cite{macrury2026efficient} gives a fixed point argument (which can be viewed as an $n$-player generalization of the two-player minimax argument) to prove the existence of a 1/2-approximate rounding scheme for the subadditive configuration LP. 
In fact, the paper shows that the guiding graph based rounding algorithms of \cite{feige2006maximizing,Seddighin2025BeatingTL} can be viewed as constructing bidding distributions that come from a certain fixed point.
The same paper gives a bidding-based view of the $O(\log \log n)$-MMS algorithm in \cite{Seddighin2025BeatingTL,feige2025multi}. Our fixed point argument in \Cref{sec:first_alloc_existence} and its polynomial time implementation in \Cref{sec:first_allocation_polytime} are based on this view.
One advantage of working with the fixed point view of \cite{macrury2026efficient} is that the corresponding distribution over bid vectors can be computed efficiently. In contrast, it seems hard to compute the optimal minimax distributions in the minimax approach of \cite{neogi2024budget,li2026toward}. 

\section{Preliminaries}\label{sec:prelims}

A valuation function $v:2^M\to \mathbb{R}_+$ is said to be subadditive if $v(S)+v(T)\ge v(S\cup T)$ holds for every $S,T \subseteq M$.
Moreover, $v$ is said to be monotone if $v(S)\le v(T)$ whenever $S \subseteq T\subseteq M$, and $v$ is said to be normalized if $v(\emptyset)=0$.
We assume throughout that the valuations we consider are subadditive, normalized and monotone.
We additionally assume, without loss of generality, that every player has strictly positive MMS value, i.e., $\MMS_i^n>0$ for all $i \in N$.
For each player $i \in N$, define $v^i_{\max}=\max_{j \in M}v_i(\{j\} )$.

Explicitly representing a subadditive valuation function would require space exponential in $m$, so in order to meaningfully talk about computational efficiency, we assume that the valuation
function is specified via a suitable oracle.
We assume access to a
\emph{demand oracle}, which takes as input prices $p_e$ for each $e \in M$ and returns a subset $T \in \argmax_{S \subseteq M}\{v(S)-p(S)\}$.  

For each player $i$ let $\mathcal{T}_i=\{T\subseteq M:v_i(T)\ge 2\MMS^n_i/3\}$. For any vector $x=(x_e)_{e\in M}$ and set $S\subseteq M$, we define $x(S)=\sum_{e\in S}x_e$. 
Consider the following packing LP and its dual:
\[
\tag{LP1}\label{lp1}
\begin{array}{@{}c@{\qquad}|@{\qquad}c@{}}
\begin{aligned}
 \max\quad &\sum_{T\in \mathcal{T}_i}\beta_T\\
 \text{s.t.}\quad &\sum_{\substack{T\in \mathcal{T}_i\\e\in T}}\beta_T\le1, \quad \forall  e\in M \\ 
 &\beta\ge  0
\end{aligned}
&
\begin{aligned}
 \min\quad &p(M)\\
 \text{s.t.}\quad &p(T)\ge 1,\quad \forall T\in\mathcal{T}_i\\
	& p \ge 0
\end{aligned}
\end{array}
\]

This packing LP can be interpreted as finding the smallest marginal $\kappa \in (0,1)$ for which there exists a distribution $x$ over sets in $\mathcal{T}_i$ for which $\Pr_{T \sim x}[j \in T]\le \kappa $ for all $j \in M$.
Note that (\ref{lp1}) and its dual are always feasible since we assume that $\MMS^n_i>0$ for all $i$. In fact, the optimal MMS partition of player $i$ induces a feasible solution to the primal with value $n$.
This fact, and other useful properties of (\ref{lp1}), are formalized in the following lemma.

\begin{lemma}\label{lem:packing}
	For every player $i \in N$, there exists a distribution $(x_{i,S})_{S \subseteq M}$ over subsets $S \subseteq M$, a price vector $p_i \in \mathbb{R}^M_+$, and $\kappa_i \in (0,1/n]$ satisfying
\begin{enumerate}
	\item $v_i(T)\ge \frac{2}{3}\MMS^n_i$ for all $T \in \supp(x_i)$.
	\item $\Pr_{T\sim x_i}[e\in T]\le \kappa_i, \forall e\in M$.
	\item $p_i(M)= \frac{1}{\kappa _i}$.
	\item For every $S \subseteq M$, if $p_i(S)<1$, then $v_i(S)<2\MMS_i^n/3$.
\end{enumerate}
\end{lemma}
\begin{proof}
	Fix a player $i \in N$.
	Let $\beta,p$ be an optimal primal-dual pair of (\ref{lp1}) over the valuation function $v_i$, and let $F$ denote the optimal value. Note that $F\ge n$ since the optimal MMS partition of player $i$ induces a feasible solution to the primal LP with value $n$.
	Define $x_{i,S} = \beta _{S}/F$ for every $S \subseteq M$, and let $\kappa _i = \frac{1}{F}$.
	Note that $\sum_{S \subseteq M}x_{i,S}=1$ and $\Pr_{T \sim x_i}[j \in T]=\sum_{S:j \in S}x_{i,S}\le \kappa _i$ for all $j \in M$.
	By strong duality, we have that $p(M)=F=\frac{1}{\kappa _i}$.
	Thus, the distribution $(x_{i,S})_{S \subseteq M}$ and prices $p$ satisfy (1), (2) and (3).
If $v_i(S)\ge2\MMS_i^n/3$, then $S\in\mathcal{T}_i$ and the dual constraint gives $p_i(S)\ge1$. The contrapositive gives (4).
\end{proof}

We use (\ref{lp1}) and its properties for the existential $\frac{1}{9}$-MMS result. However, this LP cannot be solved in polynomial time.
For the polynomial time algorithm, we will make use of another LP, which can be solved in polynomial time given demand oracle access to the valuation functions.
Fix a player $i \in N$. Consider the following LP, which is parameterized by a subset $S \subseteq M$ and value $\kappa \in (0,1)$.

\[
\tag{LP2}\label{lp2}
\begin{array}{@{}c@{\quad}|@{\quad}c@{}}
\begin{aligned}[t]
 \max\quad &\sum_{T\subseteq S}v_i(T)x_T\\
 \text{s.t.}\quad &\sum_{T:e\in T}x_T\le\kappa,\quad \forall e\in S\\
 &\sum_{T\subseteq S}x_T\le1\\
 &x\ge0
\end{aligned}
&
\begin{aligned}[t]
 \min\quad &\kappa p(S)+\mu\\
 \text{s.t.}\quad &p(T)+\mu\ge v_i(T),\quad \forall T\subseteq S\\
 &p,\mu\ge0
\end{aligned}
\end{array}
\]

Let $\LPi(\kappa ,S)$ denote the above LP, and $V_{i}(\kappa,S)$ denote the optimal value of $\LPi(\kappa ,S)$. 
(\ref{lp2}) can be viewed as maximizing, over all distributions $(x_{S})_{S \subseteq M}$ with marginals $\Pr_{T \sim x}[j \in T]$ bounded by $\kappa $, the expected value $\mathbb{E}_{T \sim x}[v(T)]$ of a set sampled from the distribution.
We will use the fact that the optimal value of (\ref{lp2}) is a subadditive function of the underlying set $S$.

\begin{restatable}{claim}{LPSubaddClaim}\label{claim:lp_subadd}
	Fix $\kappa \in (0,1)$.
	The function $V_{i}(\kappa ,S)$ is subadditive. That is, $V_{i}(\kappa ,S\cup T) \le V_{i}(\kappa ,S) + V_{i}(\kappa ,T)$ for all $S,T \subseteq M$.
\end{restatable}

The bounded marginal LP and its dual can be solved in polynomial time using demand oracle access to $v_i$.
This can be done by the Ellipsoid method, where a demand oracle can be used to construct a separation oracle for the dual.
This is done in the following manner:
Given a vector $(p,\mu )$, in order to check if it is feasible, we need to check whether $v(T)-p(T) \le \mu $ holds for all $T \subseteq S$.
This can be done by calling a demand oracle on prices $p$, and checking if $\max\{v(T)-p(T):T \subseteq S\} \le \mu $.
If it does, then $(p,\mu )$ is feasible. Otherwise, the maximum demand set $T^*$ satisfies $v(T^*)-p(T^*)> \mu $ which serves as the violated constraint.
Given this separation oracle for the dual, the Ellipsoid method can then be used to find an optimal primal-dual pair $x,(p,\mu )$.
Moreover, using standard arguments, it can also be shown that the support of $x$ is polynomial in the number of primal constraints. 

\begin{claim}\label{claim:lp_solve}\cite{neogi2025budget}
	There exists an algorithm that returns an optimal primal and dual solution $x,(p,\mu )$ of the LP, for which $|\supp(x)|$ is polynomial in $n,m$. Moreover, the algorithm runs in polynomial time when given demand oracle access to $v_1,\ldots,v_n$. 
\end{claim}

Furthermore, we will make use of the following two lemmas proved in earlier work.
The first is a multiallocation to allocation conversion lemma proved in \cite{feige2025multi}.
We say that a collection of sets $(A_1,\ldots,A_n)$, with $A_i\subseteq M$ for each $i \in [n]$, is a $d$-multiallocation if every item $j \in M$ is in at most $d$ of these sets.

\begin{theorem}\cite{feige2025multi}\label{thm:multialloc-to-alloc}
	Let $d\ge 2$ be a power of 2, and let $(A_1,\ldots,A_n)$ be a $d$-multiallocation. Suppose that every agent $i$ has a subadditive valuation $v_i$ with $\max_{j \in M}v_i(\{j\} ) = v^i_{\max}$.
	Then there exists an allocation $(A_1',\ldots,A_n')$ such that \[ v_i(A_i')\ge \frac{v_i(A_i)}{d} - \left( \frac{d-1}{d} \right)v^i_{\max} \qquad \text{ for every } i \in N. \] 
\end{theorem}

We will also make use of the following set splitting lemma, initially proved in \cite{dobzinski2024constant}.

\begin{restatable}{lemma}{SetSplittingLemma}\cite{dobzinski2024constant}\label{claim:set-splitting}
	Let $v:2^M\to \mathbb{R}_+$ be subadditive.
	Let $(x_S)_{S \subseteq M}$ be a distribution of sets for which $\Pr_{S \sim x}[j \in S]\le \kappa $ for all $j \in M$, and $\mathbb{E}_{S \sim x}[v(S)]=\mu$. Further, assume that $x$ has support size polynomial in $m$. Then one can compute in polynomial time another distribution $(\widehat{x}_S)_{S \subseteq M}$ such that $\Pr_{S \sim \widehat{x}}[j \in S]\le \kappa $ and \[ v(S)\ge \frac{\mu}{3}-v_{\max}, \qquad \text{for all } S \in \supp(\widehat{x}) \]
	where $v_{\max}=\max_{j \in M}v(\{j\} )$. 
\end{restatable}

Let $\theta = \frac{\sqrt{5}-1}{2}$.
We will also use the following concentration result for subadditive functions, whose proof is in Appendix \ref{sec:subadd_conc}.

\begin{restatable}{lemma}{SubadditiveConcentrationLemma}\label{lem:subadd_conc}
	Let $f:2^M\to\mathbb R_{\ge0}$ be normalized, monotone, and subadditive, and suppose $f(\{e\})\le\delta$ for all $e\in M$, where $\delta\ge0$. 
	Let $R$ be a random subset of $M$ where every item is placed in $R$ independently with probability $\frac{1}{2}$. For every integer $t\ge1$, we have, \[\Pr\!\left[f(R)<\frac{f(M)-(t-1)\delta}{3}\right]\le \theta^t.\]
\end{restatable}

\section{Existential Result}\label{sec:existential_result}

In this section, we will prove \Cref{thm:MMS_existence}: the existence of 9-approximate MMS allocations when the players' valuations are subadditive.
Throughout this section, for every player $i \in N$, fix a distribution $(x_{i,S})_{S \subseteq M}$ and prices $p_i$ satisfying the properties in \Cref{lem:packing}, and set $\kappa _i = \frac{1}{p_i(M)}$ as per the lemma.

As mentioned previously, the proof involves computing two allocations, and using \Cref{thm:multialloc-to-alloc} to convert the corresponding 2-multiallocation into an allocation.
The larger a player's packing LP value, the more aggressively she can bid in the first allocation. On the other hand, the smaller her packing LP value, the easier it is to accommodate her in the second allocation. Thus, the players who are difficult to accommodate in the second allocation are precisely the ones most likely to be satisfied by the first.

\Cref{sec:first_alloc_existence} and \Cref{sec:second_alloc_existence} give the construction of the first and second allocations respectively, and prove their required properties.
Then, in \Cref{sec:multialloc}, we show how to combine the two allocations to prove the existence of constant-MMS allocations.

\subsection{First Allocation: Mirroring Bids}\label{sec:first_alloc_existence}

The main result of this section is the following lemma.
The lemma constructs the first allocation, under the premise that $x_i,\kappa _i$ are given from \Cref{lem:packing}. It states that, if $U$ is the set of players unhappy with the first allocation, then $\sum_{i \in U}\frac{1}{\kappa _i}\le n^2$.
Recall that $\frac{1}{\kappa _i}$ is precisely the optimal value of (\ref{lp1}) for player $i$, by \Cref{lem:packing}. Thus, the lemma states that the sum of the packing LP values over all the unhappy players is small. We will later use this property for the second allocation.

\begin{lemma}[First Allocation]\label{lem:first_allocation}
	For each $i \in N$, let $\kappa _i \in (0,\frac{1}{n}]$.
	Suppose that one is given distributions $(x_{i,S})_{S \subseteq M}$ over subsets of $M$, for each $i \in N$, such that $v_i(S)\ge \tau_i$ for all $S \in \supp(x_i)$ and $\Pr_{S \sim x_i}[j \in S]\le \kappa _i$ for all $j \in M$.
	Then, there exists an allocation $(A_i)_{i \in N}$ to the agents such that, setting $U = \{ i \in N: v_i(A_i) < \frac{1}{2} \tau_i  \}$, we have, \[ \sum_{i \in U} \frac{1}{\kappa _i} \le n^2. \] 
\end{lemma}

We will later invoke the above lemma on $\tau _i = \frac{2}{3}\MMS^n_i$ to prove the existential result.
As mentioned in \Cref{sec:technical_overview}, we will prove the lemma by showing the existence of bids $b_1,\ldots,b_n \in \mathbb{Z}^M_+$ such that setting $A_i=\{j \in M:b_{ij}>\max_{k\neq  i}b_{kj}\}$ satisfies the guarantees in the lemma. 

We prove the existence of these bids by a fixed point argument.
Define $d_i=\lfloor \frac{1}{\kappa _i n} \rfloor$ for every player $i \in N$.
Fix some $B \ge n^2\max_i \kappa _i$. 
Let $\Lambda $ be the space of distributions $\mathcal{B}$ over vectors $b \in \mathbb{Z}_+^m$ satisfying $\mathbb{E}_{b\sim \mathcal{B}}[b_{j}]\le \frac{B}{n}$ for every $j \in [m]$.
Fix $i \in N$ and distributions $\mathcal{B}_k \in \Lambda $ for each player $k \in N-\{i\}$.
Recall that $(x_{i,S})_{S \subseteq M}$ is a distribution over subsets with $\Pr_{T \sim x_i}[j \in T]\le \kappa _i$ for all $j\in M$.
Define the mirroring protocol ${\mathcal{M}}_i(\mathcal{B}_{-i})$ to be the distribution over vectors $b_i$ obtained from the following process:
\begin{enumerate}
	\item Sample $b^1_k,\ldots,b^{d_i}_k \sim \mathcal{B}_k$ for every $k \in N-\{i\}$ independently.
	\item Sample a set $T \sim (x_{i,S})_{S \subseteq [m]}$ independently and define $b_i$ according to \[ b_{ij} =
	\begin{cases}
		1+ \max_{k \in N-\{i\} } \max_{\ell\in [d_i]} b^\ell_{k j} & \text{ if } j \in T \\
		0 & \text{ otherwise}
	\end{cases} \] 
\end{enumerate}

Let's verify that ${\mathcal{M}}_i(\mathcal{B}_{-i}) \in \Lambda $.
We need to show that $\mathbb{E}_{b_i \sim {\mathcal{M}}_i(\mathcal{B}_{-i})}[b_{ij}] \le \frac{B}{n}$.
Fix some $j \in [m]$. We have,
\begin{align*}
	\mathbb{E}_{b_i \sim {\mathcal{M}}_i(\mathcal{B}_{-i})} \left[ b_{ij} \right] &\le \mathbb{E}_{T,b^1_k,\ldots,b^{d_i}_k \sim \mathcal{B}_k, \forall k\in N-\{i\} } \left[ 1[j \in T] \cdot \left( 1+ \max_{k \in N-\{i\}  } \max_{\ell \in [{d_i}]} b^\ell_{k j}\right) \right] \\ 
	&\le \kappa _i \cdot \mathbb{E}_{b^1_k,\ldots,b^{d_i}_k \sim \mathcal{B}_k, \forall k \in N-\{i\} } \left[1+ \max_{k \in N-\{i\}  }\max_{\ell \in [{d_i}]} b^\ell_{k j}\right]\\
	&\le \kappa _i\cdot \mathbb{E}_{b^1_k,\ldots,b^{d_i}_k \sim \mathcal{B}_k, \forall k \in N-\{i\} } \left[1+ \sum_{k \in N-\{i\}  }\sum_{\ell \in [{d_i}]} b^\ell_{k j}\right]\\
	&= \kappa _i+\kappa _i\cdot \sum_{k \in N-\{i\}  } \sum_{\ell\in [{d_i}]} \mathbb{E}_{b^\ell_k \sim \mathcal{B}_k}[b^\ell_{k j}] \\
	&\le  \kappa _i+ \kappa _i \cdot\sum_{k \in N-\{i\}  } \sum_{\ell \in [{d_i}]} \frac{B}{n}\\
	&\le  \kappa _i+ \kappa _id_i (n-1)\cdot \frac{B}{n}\\
	&\le \frac{B}{n} 
\end{align*}

The second line uses the independence of the sampled bids $b^1_{k},\ldots,b^{d_i}_k$ from the set $T$, and the fact that $\Pr_{T \sim x_i}[j \in T]\le \kappa _i$. The third line upper bounds the max with a sum. The fifth line uses the fact that $\mathcal{B}_k \in \Lambda $ for all $k \in N-\{i\}$.
The final inequality uses $B \ge n^2 \max_i \kappa_i$ and $d_i = \left\lfloor \frac{1}{n\kappa_i} \right\rfloor$.

The following claim proves that, if a player uses bids according to her mirroring protocol, which makes $d_i$ samples of the bids of the other players, then she is unhappy in the resulting allocation with probability at most $\frac{1}{d_i+1}$.
The proof of the claim is nearly identical to the proof of Claim B.2 in \cite{macrury2026efficient}.

\begin{claim}\label{claim:mms_guarantee}\cite{macrury2026efficient}
	Suppose that $(\mathcal B_k)_{k\in N}$ satisfies $\mathcal{B}_i\overset{d}{=}{\mathcal{M}}_i(\mathcal{B}_{-i})$ for every $i\in N$. 
	If the bid vectors $b_i \sim \mathcal{B}_i$ are sampled independently and $A_i=\left\{j\in M:b_{ij}>\max_{k\in N-\{i\}}b_{kj}\right\}$, then, for every $i\in N$,
 \[
 \Pr\left[v_i(A_i) < \frac{1}{2}\tau_i\right] \le \frac{1}{d_i+1}.
 \]
\end{claim}
\begin{proof}
	Fix $i\in N$. Because $\mathcal B_i={\mathcal M}_i(\mathcal B_{-i})$, we may generate $b_i$ as follows: Sample $T$ according to \((x_{i,S})_{S\subseteq[m]}\), and, for every $\ell\in[d_i]$ and $k\in N\setminus\{i\}$, independently sample
\(
b_k^\ell\sim\mathcal B_k.
\)
Independently of these samples, let \(b_k^0:=b_k\sim\mathcal B_k\) be the actual bid of each \(k\in N\setminus\{i\}\). 
For every \(\ell\in\{0,\ldots,d_i\}\) and \(j\in[m]\), define
\(
q^\ell_j=\max_{k\in N-\{i\}}b_{kj}^\ell.
\)


Fix \(\widetilde{T}\in\operatorname{supp}(x_i)\) and condition on \(\{T=\widetilde{T}\}\). Under this conditioning, we have
\[
b_{ij}=
\begin{cases}
1+\max_{\ell\in[d_i]}q^\ell_j,&j\in \widetilde{T},\\
0,&j\notin \widetilde{T}.
\end{cases}
\]
Because all bids are integral, the set $A_i$ allocated to player $i$ is exactly
\[
A_i=\left\{j\in T:1+\max_{\ell\in[d_i]}q^\ell_j > q^0_j\right\}
=\left\{j\in \widetilde{T}:\max_{\ell\in[d_i]}q^\ell_j\ge q^0_j\right\}.
\]

For every \(p\in\{0,\ldots,d_i\}\), define $X_p:=\left\{j\in \widetilde{T}:q^p_j>\max_{\ell\in\{0,\ldots,d_i\}\setminus\{p\}}q^\ell_j\right\}$ and $Y_p:=\widetilde{T}\setminus X_p$.
Note that \(A_i=Y_0\).

The sets \(X_0,\ldots,X_{d_i}\) are pairwise disjoint. They need not partition \(\widetilde{T}\), because an item may have a tie for the largest bid. Nevertheless, for any distinct \(p,q\in \{0,\ldots,d_i\} \),
\[
Y_p\cup Y_q=(\widetilde{T}\setminus X_p)\cup(\widetilde{T}\setminus X_q)=\widetilde{T}.
\]
By subadditivity, this implies that 
\(
v_i(\widetilde{T})\le v_i(Y_p)+v_i(Y_q).
\)
It follows that, for every realization of \((q^0,\ldots,q^{d_i})\), there is at most one index \(p\) such that
\(
v_i(Y_p)<\frac12v_i(\widetilde{T}).
\)
Indeed, if this inequality held for two distinct indices \(p,q \in \{0,\ldots,d_i\} \), then we would have 
\(
v_i(\widetilde{T})\le v_i(Y_p)+v_i(Y_q)<v_i(\widetilde{T}),
\)
a contradiction.

The vectors \(q^0,\ldots,q^{d_i}\) are independent and identically distributed. Therefore the random sets \(Y_0,\ldots,Y_{d_i}\) have identical distributions.

Let
\(
Z_p:=\mathbf 1\left\{v_i(Y_p)<\frac12v_i(\widetilde{T})\right\}.
\)
We have
\(
\sum_{p=0}^{d_i} Z_p\le1
\) for every realization.
Taking conditional expectations and using the fact that $Y_0,\ldots,Y_{d_i}$ are identically distributed gives
\[
(d_i+1)\Pr\left[v_i(Y_0)<\frac12v_i(\widetilde{T})\,\middle|\,T=\widetilde{T}\right]
=\mathbb E\left[\sum_{p=0}^{d_i} Z_p\,\middle|\,T=\widetilde{T}\right]
\le1.
\]
Recall that $A_i=Y_0$. Hence,
\[
\Pr\left[v_i(A_i)\ge\frac12v_i(\widetilde{T})\,\middle|\,T=\widetilde{T}\right]\ge\frac{d_i}{d_i+1}.
\]
Recall that we have \(v_i(\widetilde{T})\ge \tau_i\) for every \(\widetilde{T}\in\operatorname{supp}(x_i)\). Removing the conditioning over \(T\) therefore yields
\[
\Pr\left[v_i(A_i)\ge \frac{1}{2}\tau_i \right]\ge\frac{d_i}{d_i+1}.
\]
This proves the claim.
\end{proof}

Using a fixed-point argument, we prove the existence of distributions over bid vectors $(\mathcal{B}_i)_{i \in N}$ such that each player is simultaneously using the mirroring protocol against the distributions of the other players.
We say that a family of bid distributions $(\mathcal{B}_i)_{i \in N}$ is \emph{mutually mirroring} if $\mathcal{B}_i \deq {\mathcal{M}}_i(\mathcal{B}_{-i})$ for all $i \in N$. Here $\deq$ denotes equality in distribution.
Since we explicitly give a constructive polynomial time implementation of \Cref{lem:first_allocation} in \Cref{sec:first_allocation_polytime}, we defer this existential proof to the appendix.

\begin{restatable}{claim}{MMSFixedPointClaim}\label{claim:mms_fixed_point_existence}
	There exists a set of mutually mirroring distributions $(\mathcal{B}_i)_{i \in N}$.
	That is, there exists a set of distributions $(\mathcal{B}_i)_{i \in N}$ over vectors in $\mathbb{Z}_+^m$ such that $\mathcal{B}_i \deq {\mathcal{M}}_i(\mathcal{B}_{-i})$ for all $i \in N$.
\end{restatable}

Now let us finish the proof of the main result of this section.

\begin{proof}[Proof of \Cref{lem:first_allocation}]
Fix a set of distributions $(\mathcal{B}_i)_{i \in N}$ satisfying $\mathcal{B}_i\overset{d}{=}{\mathcal{M}}_i(\mathcal{B}_{-i})$ for all $i \in N$, the existence of which is guaranteed by \Cref{claim:mms_fixed_point_existence}.
Independently sample $b_i \sim \mathcal{B}_i$ for every $i \in N$, and set $A_i=\{j \in M:b_{ij}>\max_{k\neq i}b_{kj}\}$. 
By \Cref{claim:mms_guarantee}, for each player $i \in N$, we have that $v_i(A_i)< \frac{1}{2}\tau_i$ with probability at most $\frac{1}{d_i+1}$.
Let $U$ be the set of agents for which $v_i(A_i) < \frac{1}{2}\tau _i$.
Thus, we have $\mathbb{E}\left[\sum_{i \in U} \frac{1}{\kappa _i} \right] \le \sum_{i \in N} \frac{1}{\kappa _i(d_i+1)} \le n^2$.
It follows that there exists an outcome $(A_i)_{i \in N}$ under which $\sum_{i \in U}\frac{1}{\kappa _i} \le n^2$ holds.
\end{proof}

\subsection{Second Allocation: Local Search}\label{sec:second_alloc_existence}

For convenience, let us define $w_i=\frac{1}{\kappa _i n^2}$ for every $i \in N$.
Lemma~\ref{lem:first_allocation} gives an outcome with $w(U)\le 1$. We now show how to allocate goods to any fixed subset $U\subseteq N$ of players satisfying $w(U)\le 1$. 
The main result of this section is the following.

\begin{lemma}[Second Allocation]\label{lem:second_allocation}
	Suppose that $U \subseteq N$ is a set of agents for which $\sum_{i \in U}w_i\le 1$. Then there exists an allocation $(B_i)_{i \in U}$ such that $v_i(B_i)\ge \frac{1}{3}\MMS^n_i$ for all $i \in U$.
\end{lemma}
\begin{proof}
For each $i \in U$, let $\mathcal{P}_i$ denote player $i$'s optimal MMS partition.
For $i\in U$ and $P\in\mathcal{P}_i$, define $\lambda ^{i,P}= \frac{w_i}{p_i(P)}$ and $a_{i,j}^P = \lambda ^{i,P}p_{ij}$ for every $j \in P$.
Observe that we have $\sum_{j \in P} a_{i,j}^{P}=w_i$ for every $P \in \mathcal{P}_i, i \in U$.

We construct $(B_i)_{i \in U}$ using a local search procedure.
We will run a local search over the set of states $(P_i,S_i)_{i \in U}$, where $P_i \in \mathcal{P}_i$ and $S_i \subseteq P_i$, for each $i \in U$, and for which $(S_i)_{i \in U}$ are pairwise disjoint.
Maximize, over the set of states $(P_i,S_i)_{i \in U}$, the potential
\begin{equation}\label{eq:potential}
 \Phi((P_i,S_i)_{i\in U})=\sum_{i \in U}(\lambda ^{i,P_i} + a_i^{P_i}(S_i))
\end{equation}
Let $(P_i^*,S_i^*)_{i \in U}$ be the state that maximizes $\Phi $.
We set $(B_i)_{i \in U}=(S_i^*)_{i \in U}$.
The following claim proves that every player in $U$ gets one-third of their MMS value in this allocation.

\begin{claim}\label{lem:second_allocation_potential}
	Suppose that $U \subseteq N$ is a set of agents for which $\sum_{i \in U}w_i\le 1$.
Every potential maximizing state $(P_i^*,S_i^*)_{i \in U}$ satisfies
\[
 v_i(S^*_i)\ge \frac{1}{3}\MMS_i^n\qquad\text{for every }i\in U.
\]
\end{claim}
\begin{proof}
Fix a maximizing state $(P_i^*,S_i^*)_{i\in U}$. 
We claim that we must have $p_i(P_i^*-S_i^*)<1$ for all $i \in U$, from which it will follow that $v_i(S^*_i)\ge v_i(P^*_i)-v_i(P^*_i-S_i^*)\ge \frac{1}{3}\MMS_i^n$, where we used the fact that $p_i(T)<1$ implies $v_i(T)< \frac{2}{3}\MMS_i^n$ (by \Cref{lem:packing}), and that $v_i(P^*_i)\ge \MMS_i^n$.

Suppose for contradiction that there is some player $i \in U$ for which $p_i(P^*_i-S^*_i)\ge 1$.
Consider uniformly sampling a set $P \sim \mathcal{P}_i$, and replacing player $i$'s pair $(P^*_i,S^*_i)$ with $(P,P)$, and replacing the pair $(P^*_k,S^*_k)$ for every other player $k \in U-\{i\} $ with $(P^*_k,S^*_k-P)$.
Observe that this results in a valid state since $(P,(S^*_k-P)_{k \in U-\{i\} })$ are pairwise disjoint.
Note that since $p_i(P^*_i-S^*_i)\ge 1$, we have that $a_i^{P_i^*}(S^*_i)\le w_i - \lambda^{i,P_i^*}$.
The expected potential increase for player $i$, over the random choice $P$, is 
\[ \Ex_{P \sim \mathcal{P}_i}[\lambda ^{i,P}+a_i^P(P) - \lambda ^{i,P_i^*} - a_i^{P_i^*}(S_i^*)] \ge  \Ex_{P \sim \mathcal{P}_i}[\lambda ^{i,P}] \] 
where we used the fact that $a_i^P(P)=w_i$ and that $a_i^{P_i^*}(S^*_i)\le w_i - \lambda^{i,P_i^*}$.
Furthermore, by the convexity of the function $f(x)=\frac{1}{x}$, we have that
\[ \Ex_{P \sim \mathcal{P}_i}[\lambda ^{i,P}] = \Ex_{P \sim \mathcal{P}_i}\left[ \frac{w_i}{p_i(P)} \right] \ge \frac{w_i}{\Ex[p_i(P)]} \ge \frac{w_i n}{p_i(M)}  = \frac{1}{n} \]
since $\Pr_{P \sim \mathcal{P}_i}[j \in P]=\frac{1}{n}$ and $p_i(M)=\frac{1}{\kappa _i}$.
Thus, the expected potential increase for player $i$ is at least $\frac{1}{n}$.

Now, we will upper bound the expected potential decrease for the other players.
Each player $k \in U-\{i\} $ has their assignment $(P_k^*,S_k^*)$ replaced by $(P^*_k,S_k^*-P)$. Hence, the total expected potential decrease of these players is
\begin{align*}
	\Ex_{P \sim \mathcal{P}_i}\left[\sum_{k \in U- \{i\} }(\lambda ^{k,P_k^*}+a_k^{P^*_k}(S^*_k)-\lambda ^{k,P_k^*}-a_k^{P^*_k}(S_k^*-P))\right] &= \sum_{k \in U-\{i\}}\Ex_{P \sim \mathcal{P}_i}[a_k^{P^*_k}(P\cap S_k^*)] \\ &= \frac{1}{n}\sum_{k \in U-\{i\}}a_k^{P^*_k}(S^*_k) \le \frac{1}{n} \sum_{k \in U-\{i\} }w_k < \frac{1}{n}
\end{align*}
where we use the fact that $\Pr_{P \sim \mathcal{P}_i}[j \in P]=\frac{1}{n}$ and $\sum_{i \in U}w_i\le 1$.
Hence the expected potential decrease of the other players is strictly less than $\frac{1}{n}$.
Thus, in expectation over the choice of $P$, the potential increases strictly.
It follows that there exists some choice $P$ for which the potential strictly increases, contradicting the maximality of $(P_i^*,S_i^*)_{i \in U}$.
\end{proof}
\end{proof}

\textbf{Remark.}
We remark here that the above local search argument and its potential can be viewed in the framework of Ghodsi et al.~\cite{Ghodsi2017FairAO}.
Ghodsi et al. define the capped valuation functions $\widehat{v}_i(S)=\min\{v_i(S),\frac{2}{5}\MMS^n_i\}$, and define the potential function $\Psi(S_1,\ldots,S_n) = \sum_{i \in N}\widehat{v}_i(S_i)$ to be the social welfare of the allocation $(S_1,\ldots,S_n)$ under the capped valuations.
They show that a potential maximizing allocation satisfies the MMS guarantees for XOS valuations.
Their proof makes use of the XOS inequality $\sum_{\ell=1}^k (v_i(S)-v_i(S-Q_\ell))\le v_i(S)$ which holds for XOS functions whenever $S \subseteq M$ and $Q_1,\ldots,Q_k$ form a partition of $S$.

Our proof can be equivalently viewed as constructing the proxy functions $\widetilde{v}_i(S)=\max_{P \in \mathcal{P}_i}(\lambda^{i,P}+a_i^P(S\cap P))$, and considering the allocation $(S_1,\ldots,S_n)$ that maximizes the social welfare $\sum_{i \in N}\widetilde{v}_i(S_i)$.
These proxy functions $\widetilde{v}_i$ are not XOS i.e. they are not the maximum over additive functions.
However, they are maximum over `affine functions' (which are additive functions plus a constant term). Indeed, by definition, $\widetilde{v}_i$ is the maximum over the affine functions $\lambda ^{i,P}+a_i^P(S\cap P)$ over all $P \in \mathcal{P}_i$.
Such maximum over affine functions can be shown to satisfy the analogous XOS inequality $\sum_{\ell=1}^k (\widetilde{v}_i(S)-\widetilde{v}_i(S-Q_\ell))\le \max_{P \in \mathcal{P}_i} a_i^{P}(S)$. This inequality suffices to use a variant of the Ghodsi et al. argument to show that the potential maximizing allocation gives a $\Omega (1)$-MMS guarantee for all the players.

\subsection{Converting the multi-allocation to an allocation}\label{sec:multialloc}

Now, we are ready to prove the main result.

\MMSExistenceTheorem*

\begin{proof}
	Let $(N_0,M_0)$ be the original MMS instance, with $n_0=|N_0|$. Start with $N=N_0,M=M_0$.
	While there exists a player $i \in N$ and an item $j \in M$ for which $v_i(\{j\} )> \frac{1}{9}\MMS^{n_0}_i$, assign the item $j$ to player $i$ and work with the residual instance $N\gets N-\{i\}$, $M\gets M-\{j\}$.
	Let $n$ be the number of agents unassigned any item at the end of this process. 
	It is known that $\MMS^{n}_i \ge \MMS^{n_0}_i$ for any such agent, i.e. this process does not decrease any player's MMS value (see for example \cite{Ghodsi2017FairAO}).
	Moreover, at the end of this process, we have that $v^i_{\max}\le \frac{1}{9}\MMS^{n}_i$ for every remaining agent $i$. We work over the residual instance $(N,M)$.
	
	Set $\tau _i=\frac{2}{3}\MMS_i^{n}$ for all $i \in N$. Furthermore, let $(x_{i,S})_{S \subseteq M}$ be the distribution and $p_i$ be the prices given by \Cref{lem:packing}, with $\kappa _i=\frac{1}{p_i(M)}$.
	Using \Cref{lem:first_allocation} over the residual instance $(N,M)$, there exists an allocation $(A_1,\ldots,A_n)$ where, letting $U\subseteq  N$ be the players for which $v_i(A_i)< \frac{1}{2}\tau _i =  \frac{1}{3}\MMS^{n}_i$, we have that $\sum_{i \in U}\frac{1}{\kappa _i}\le n^2$.
	Now, using \Cref{lem:second_allocation} over the set of players $U$ and items $M$, there exists an allocation $(B_i)_{i \in U}$ such that $v_i(B_i)\ge \frac{1}{3}\MMS^{n}_i$ for all $i \in U$.

	Consider the 2-multiallocation $(Q_1,\ldots,Q_n)$ where $Q_i = A_i$ for every $i \in N-U$ and $Q_i=B_i$ for $i \in U$.
	Note that $v_i(Q_i)\ge \frac{1}{3}\MMS^{n}_i$, and that $v^i_{\max}\le \frac{1}{9}\MMS^{n}_i$ for every $i \in N$.
	By \Cref{thm:multialloc-to-alloc}, it follows that there exists an allocation $(A_1^*,\ldots,A_n^*)$ such that \[ v_i(A_i^*) \ge \frac{\MMS^{n}_i}{6}- \frac{v^i_{\max}}{2} \ge \frac{\MMS^{n}_i}{9}\ge \frac{\MMS^{n_0}_i}{9} \]
	for every $i \in N$. This proves the theorem. 
\end{proof}

\section{Polynomial time algorithm for maximin share}

In this section, we prove \Cref{thm:MMS_polytime}: a polynomial time algorithm that computes a constant-approximate MMS allocation for subadditive valuations.
For the polynomial time algorithm, we use (\ref{lp2}) instead of (\ref{lp1}), which can be solved in polynomial time using demand oracles.
However, using (\ref{lp2}) also gives us worse approximation factors.

Recall that $V_i(\kappa _i,S)$ denotes the optimal value of $\LPi(\kappa _i,S)$.
Our algorithm gives a guarantee against the stronger benchmark $V_i(\frac{1}{n},M)$ for each player $i$. Observe that $V_i(\frac{1}{n},M)\ge \MMS^n_i$, and so getting a constant-factor guarantee versus the LP value suffices to get one against MMS. The advantage of using the LP objective is that its value can be computed in polynomial time (using demand oracles).  
For the polynomial time implementation, we deviate from the definitions of $x_i,p_i,\kappa _i$ used in the existential result, and instead we will choose $\kappa _i$ so that $V_i(\kappa _i,M)=cV_i(\frac{1}{n},M)$, for some constant $c \in (0,1)$ to be decided later.
We then set $x_i$ to be the optimal primal distribution of $\LPi$ with marginals $\kappa _i$.
This distribution $x_i$ will be used as a replacement for the distribution given by \Cref{lem:packing} in the existential proof.
Particularly, using a lemma from \cite{dobzinski2024constant}, we can modify $x_i$ to another distribution $z_i=(z_{i,S})_{S \subseteq M}$ that satisfies the properties given by \Cref{lem:packing}.

In \Cref{sec:first_allocation_polytime}, we provide a polynomial time implementation of \Cref{lem:first_allocation}. Specifically, we show that in polynomial time we can round the fractional solution $(z_1,\ldots,z_n)$ into an allocation $(A_1,\ldots,A_n)$ for which $\sum_{i \in U}\frac{1}{\kappa _i}\le n^2(1+\frac{1}{2n})$, where $\kappa _i$ is now chosen so that $V_i(\kappa _i,M)=cV_i(\frac{1}{n},M)$, and $U$ is the set of players `unhappy' with the allocation.
In \Cref{sec:second_alloc_polytime}, we give a variant of the potential argument of \Cref{lem:second_allocation} that uses the optimal primal and dual variables of (\ref{lp2}).
Then, we combine the two allocations in \Cref{sec:polytime_combine}. Unlike the existential result, we cannot use the multiallocation-to-allocation lemma of \cite{feige2025multi}, as it has no known polynomial time implementation.
Instead, we use random partitioning: We partition the items into two parts $M_1,M_2$, where each item is placed into either $M_1$ or $M_2$ independently with probability $\frac{1}{2}$.
We run the first allocation over items in $M_1$ and the second allocation over items in $M_2$.
Using concentration results for subadditive functions, we show that the optimal values of (\ref{lp2}) is suitably controlled when restricting to the parts $M_1,M_2$. Since the first and second allocations get their guarantees against the LP optimum, this implies that both the allocations get suitable guarantees against the LP optimum over $M$.

\subsection{Polynomial time implementation of the first allocation}\label{sec:first_allocation_polytime}

In this section, we will show that one can efficiently sample from a family of mutually mirroring distributions, thus giving a polynomial time implementation of \Cref{lem:first_allocation}. 
We follow the framework in \cite{macrury2026efficient}, and give a recursive algorithm that samples bids from a family of distributions $(\mathcal{B}_i)_{i \in N}$ satisfying $\mathcal{B}_i\deq \mathcal{M}_i(\mathcal{B}_{-i})$.
The main result of this section is the following.

\begin{lemma}[Polynomial time implementation of \Cref{lem:first_allocation}]\label{lem:first_alloc_polytime}
	For each $i \in N$, let $\kappa _i \in (0,\frac{1}{n}]$.
	Suppose that one is given distributions $(x_{i,S})_{S \subseteq M}$ over subsets of $M$, for each $i \in N$, such that $v_i(S)\ge \tau_i$ for all $S \in \supp(x_i)$ and $\Pr_{S \sim x_i}[j \in S]\le \kappa _i$ for all $j \in M$.
	Then, in expected polynomial time, one can find an allocation $(A_i)_{i \in N}$ to the agents such that, setting $U = \{ i \in N: v_i(A_i) < \frac{1}{2} \tau_i  \}$, we have, \[ \mathbb{E}\left[\sum_{i \in U} \frac{1}{\kappa _i} \right]\le n^2. \] 
\end{lemma}

We describe a randomized recursive algorithm that, given a player $i \in N$, and a subset $S\subseteq M$, computes bids sampled from the mirroring strategy for player $i$ restricted to the items in $S$.
Recall that $d_i= \left\lfloor \frac{1}{n \kappa_i} \right\rfloor$ for all $i \in N$.



The algorithm is given in Algorithm \ref{alg:findbids}, and can be seen as analogous to the RecHeight algorithm in \cite{macrury2026efficient}.

\begin{algorithm}\label{alg:findbids}
	\caption{$\Sim(i,S)$}
	
	\textbf{Input:} $i \in N$, $S \subseteq M$,
	\textbf{Output:} A vector $b_i \in \mathbb{Z}^S_+$,
	\textbf{Goal:} Find bids for player $i$ over the set $S$

	Sample a set $T \sim  (x_{i,S})_{S \subseteq M}$.

	\uIf{$S \cap T=\emptyset$}{ Return the all-zero vector. }

	\ElseIf{$S \cap T\neq\emptyset$}{Recursively compute $b^\ell_k = \Sim(k,S\cap T)$ for every $k \in N-\{i\}, \ell \in [d_i]$

	Construct $b_i \in \mathbb{Z}^S_+$ where
	\[
	b_{ij} = \begin{cases}
		1 + \max_{k \in N-\{i\}} \max_{\ell \in [d_i]} b^{\ell}_{k j} & \text{if } j \in S\cap T, \\
		0 & \text{otherwise}.
	\end{cases}
	\]

	Return $b_i$}
\end{algorithm}

We first prove the following claim, analogous to Lemma 3.3 in \cite{macrury2026efficient}.

\begin{claim}\label{claim:sim_restriction}
	Fix $i \in N$.
	Let $H \subseteq H' \subseteq M$. 
	Suppose we construct a bid vector $b \in \mathbb{Z}^H_+$ by taking $d = \Sim(i,H') \in \mathbb{Z}^{H'}_+$ and then setting $b_j = d_j$ for $j \in H$ (equivalently, $b$ is obtained from $d$ by dropping coordinates of $d$ corresponding to items $j$ not in $H$).
	Then the resulting distribution over $b \in \mathbb{Z}^H_+$ is identical to the distribution over bids returned by $\Sim(i,H)$.
\end{claim}
\begin{proof}
	We couple the procedures $\Sim(i,H')$ and $\Sim(i,H)$ by using the same sampled set $T$ at every corresponding recursive call, matching child calls by their player and sample indices $(k,\ell)$.
	In other words, we couple the random sets sampled in both procedures $\Sim(i,H')$ and $\Sim(i,H)$ so that the set $T$ sampled at the root is the same for both calls, and each subcall $b^\ell_k=\Sim(k,S\cap T)$ is coupled in a similar way in both procedures, for all $k \in N-\{i\}$ and $\ell \in [d_i]$.

	Consider the output $b_{H'}$ of a run of $\Sim(i,H')$ which has finite termination depth.
	Then, $b_{H'}|_H$ is obtained by simply dropping all coordinates of $b_{H'}$ outside $H$. Equivalently, $b_{H'}|_H$ is the output vector obtained by restricting every input item set of $\Sim(i,H')$ to $H$, since the values for any coordinates outside $H$ are never used to define $b_{H'}|_H$. For any child node of the root of the recursion indexed by $k\in N-\{i\}$ and $\ell\in[d_i]$, the restricted item set now becomes $(H'\cap T)\cap H=T\cap H$, which is identical to the item set in the corresponding child call in the coupled run of $\Sim(i,H)$.
	If $T\cap H=\emptyset$, the coupled run of $\Sim(i,H)$ instead returns the all-zero vector, which agrees with $b_{H'}|_H$ since bids outside $T$ are zero.

	Applying the argument inductively on the depth of the recursion, we get the equality of all restricted item sets for this run, discarding branches with empty restricted item sets, and thus, $b_{H'}|_H=b_H$ under the coupling, where $b_H$ is the output of $\Sim(i,H)$. 
	By the argument of \Cref{lem:findbids_polytime}, since the recursion terminates in finite time almost surely for any input subset, we have $b_{H'}|_H\overset{d}{=}b_H$.
\end{proof}

The following lemma states that the $\Sim$ algorithm samples from a collection of bid distributions $(\mathcal{D}_1,\ldots,\mathcal{D}_n)$ where each $\mathcal{D}_i$ is obtained by using the mirroring protocol on $\mathcal{D}_{-i}$.

\begin{lemma}\label{lem:findbids_mm}
	For every $i \in N$, let $\mathcal{D}_i$ be the distribution over bids returned by $\Sim(i,M)$.
	Then $(\mathcal{D}_1,\ldots,\mathcal{D}_n)$ are mutually mirroring. That is, they satisfy $\mathcal{D}_i \deq \mathcal{M}_i(\mathcal{D}_{-i})$ for all $i \in N$.
\end{lemma}
\begin{proof}
	We need to show that $\mathcal{D}_i \deq \mathcal{M}_i(\mathcal{D}_{-i})$ for every $i \in N$.
	Under input $(i,M)$ the $\Sim$ algorithm proceeds by sampling a set $T$ from $(x_{i,S})_{S \subseteq M}$. Then the algorithm calls $\Sim(k,T)$ to get bids $b_k^\ell \in \mathbb{Z}^T_+$ for every $k \in N-\{i\},\ell \in [d_i]$.
	The algorithm then outputs the vector $b_i$ where $b_{ij} = 1+\max_{k \in N-\{i\},\ell \in [d_i] }b^\ell_{k j}$ for every $j \in T$ and $b_{ij}=0$ for $j \not\in T$.


	By \Cref{claim:sim_restriction}, the distribution over bids $b^\ell_{k}$ returned by the call to $\Sim(k,T)$ is identical to sampling a bid $b$ from the distribution $\mathcal{D}_k$ returned by $\Sim(k,M)$, and then setting $b_j=0$ for all $j\not\in T$.

	Thus the distribution of bids returned by $\Sim(i,M)$ is identical to taking samples $\widetilde{b}^\ell_k \sim \mathcal{D}_k$ for all $\ell \in [d_i],k \in N-\{i\}$, sampling a set $T \sim (x_{i,S})_{S \subseteq M}$ and then setting $b_{ij} = 1+\max_{k \in N-\{i\}, \ell\in [d_i] }\widetilde{b}^\ell_{k j}$ for items $j \in T$.
	By the definition of $\mathcal{M}_i$, this is identical to $\mathcal{M}_i(\mathcal{D}_{-i})$.
\end{proof}

Finally, the next lemma proves the expected polynomial runtime of $\Sim$. The proof is analogous to the proof of Lemma 3.2 in \cite{macrury2026efficient}.

\begin{lemma}\label{lem:findbids_polytime}
	$\Sim(i,M)$ terminates almost surely, and uses at most $mn$ recursive steps in expectation. 
\end{lemma}
\begin{proof}
	Let $Z_r$ denote the sum of sizes of the input sets in the recursion tree at depth $r$ with $Z_0=m$. Then, for a recursive node corresponding to $\Sim(i,S)$ with sampled set $T$, the expected sum of sizes of the input sets for its children is:
	\[
	\mathbb{E}_{T\sim x_i}\left[\sum_{k\in N-\{i\}}\sum_{\ell\in[d_i]}|S\cap T|\right]
	=(n-1)\sum_{j\in S}d_i\Pr_{T\sim x_i}[T\ni j]
	\le\left(1-\frac{1}{n}\right)|S|,
	\]
	where we use the bound $\Pr_{T\sim x_i}[T\ni j]\le \kappa _i$ with $d_i\le \frac{1}{\kappa _i n}$.
	This shows that $\mathbb{E}[Z_r\mid Z_{r-1}]\le(1-1/n)Z_{r-1}$, and thus $\mathbb{E}[Z_r]\le(1-1/n)^r m$. 
	Summing over all $r$, we conclude that $\mathbb{E}[\sum_r Z_r]\le mn$.
	Every recursive call has a nonempty input set, and so the expected number of recursive calls is at most $mn$. 
	Since the expected total size of the input sets in the recursion tree is finite, the number of nodes in the recursion tree is finite almost surely.
\end{proof}

Now let us combine everything to prove the main result of this section.

\begin{proof}[Proof of \Cref{lem:first_alloc_polytime}]
	Consider the following algorithm:
	For every $i \in N$, compute $b_i = \Sim(i,M)$.
	Allocate to each player $i \in N$ the set $S_i = \{j \in M: b_{ij} > \max_{k \in N-\{i\} } b_{k j}\}$.

	By \Cref{lem:findbids_polytime}, this algorithm runs in time polynomial in $n,m$, in expectation.
	For every $i \in N$, let $\mathcal{D}_i$ denote the distribution of bids returned by $\Sim(i,M)$. Note that $b_i$ is distributed according to $\mathcal{D}_i$ for every $i \in N$.
	By \Cref{lem:findbids_mm}, it follows that the distributions $(\mathcal{D}_1,\ldots,\mathcal{D}_n)$ are mutually mirroring, that is, $\mathcal{D}_i\deq \mathcal{M}_i(\mathcal{D}_{-i})$ for all $i \in N$.
	Then by \Cref{claim:mms_guarantee}, it follows that
	\[
	\Pr\left[v_i(S_i)<\frac12\tau_i\right]\le\frac{1}{d_i+1}
	\]
	for every $i\in N$. 
	Setting $U=\{i\in N:v_i(S_i)<\tau_i/2\}$, linearity of expectation gives
	\begin{align*}
	\mathbb{E}\left[\sum_{i\in U}\frac{1}{\kappa_i}\right]
	=\sum_{i\in N}\frac{1}{\kappa_i}\Pr[i\in U] 
	\le\sum_{i\in N}\frac{1}{\kappa_i(d_i+1)}
	\le\sum_{i\in N}n=n^2,
	\end{align*}
	where the last inequality follows from $d_i=\lfloor 1/(n\kappa_i)\rfloor$, and hence $d_i+1>1/(n\kappa_i)$.
\end{proof}

\subsection{Polynomial time implementation of the second allocation}\label{sec:second_alloc_polytime}


The main result of this section is a variant of \Cref{lem:second_allocation} that uses the duals of (\ref{lp2}) instead of (\ref{lp1}).

\begin{lemma}\label{lem:second_alloc_polytime}
	Fix $\kappa _i \in (0,\frac{1}{n}]$ for every $i \in U$.
	Let $U \subseteq N$ be a subset of players for which $\sum_{i \in U}\frac{1}{\kappa _i}\le n^2 \left(1+\frac{1}{2n}\right)$.
	Suppose that one is given distributions $(z_{i,S})_{S \subseteq M}$ over subsets of $M$, for each $i \in U$, such that $v_i(S)\ge \alpha _i$ for all $S \in \supp(z_i)$ and $\Pr_{S \sim z_i}[j \in S]\le \frac{1}{n}$ for all $j \in M$, and $|\supp(z_i)|$ is polynomial in $n,m$.
	Then, in polynomial time, one can find an allocation $(B_i)_{i \in U}$ to the agents in $U$ such that $v_i(B_i)\ge \alpha _i - V_i(\kappa _i,M)$ for all $i \in U$.
\end{lemma}
\begin{proof}
	We will construct a local search algorithm similar to \Cref{lem:second_allocation}.
We may assume that $\alpha_i>V_i(\kappa_i,M)$ for every $i\in U$, since any player with $\alpha_i\le V_i(\kappa_i,M)$ can be assigned the empty set and removed from $U$ before the local search. 
Since $z_i$ is feasible for $\LPi(1/n,M)$, we have $V_i(1/n,M)\ge\alpha_i>V_i(\kappa_i,M)$, and hence $\kappa_i\le 1/n$ for every remaining player.
For convenience, define $w_i = \frac{1}{\kappa _i n^2}$ for all $i \in U$.
For every $i \in U$, let $(p_i,\mu _i)$ denote the optimal dual solution to $\LPi(\kappa _i,M)$.

We will run a local search procedure where each player $i$ picks a set $H_i \in \supp(z_i)$ and a subset $S_i \subseteq H_i$.
Given a set $H \in \supp({z}_i)$, let $\lambda ^{i,H} = \frac{w_i \kappa _i p_i(M)}{ p_i(H) }$, and define $a^H_{i,j}= \frac{w_i p_{i,j}}{p_i(H)}$ for all $j \in H$.
When a player $i$ is assigned a pair $(H,S)$ with $H \in \supp({z}_i),S \subseteq H$, she gets `proxy value' $\lambda^{i,H}+\sum_{j \in S}a^H_{i,j}$.
Define the potential 
\[\Phi ((H_i,S_i)_{i \in U})=\sum_{i \in U}(\lambda ^{i,H_i} + a_i^{H_i}(S_i))\] to be the sum of the proxy values of all the players.

Now we describe the local search procedure.
We initialize the local search by choosing any $H_i \in \supp(z_i)$ and setting $S_i=\emptyset$, for every player $i \in U$.
Let $(H_i,S_i)_{i \in U}$ be the current assignment. 
If $p_i(H_i\setminus S_i)>V_i(\kappa_i,M)-\mu _i$ for some player $i \in U$, we compute the set of assignments obtained by picking some $H \in \supp(z_i)$ and replacing player $i$'s pair $(H_i,S_i)$ with $(H,H)$ and updating the pair of every other player $\ell\in U-\{i\}$ to $(H_\ell,S_\ell\setminus H)$.
From this set, we move to the one that maximizes the potential $\Phi $.
Otherwise, if $p_i(H_i\setminus S_i)\le V_i(\kappa _i,M) - \mu _i$ for all players $i \in U$, we return the current assignment $(S_i)_{i \in U}$ as the allocation.
The algorithm is described in Algorithm~\ref{alg:local_search}.

\begin{algorithm}
	\caption{Local search for the second allocation}\label{alg:local_search}
	\DontPrintSemicolon
	\textbf{Input:} $n$, $M$, $U\subseteq N$ and $(v_i,\kappa_i,\alpha_i,z_i)_{i\in U}$ as in \Cref{lem:second_alloc_polytime}.\;
	\textbf{Output:} An allocation $(B_i)_{i\in U}$ satisfying $v_i(B_i)\ge\alpha_i-V_i(\kappa_i,M)$ for every $i\in U$.\;
	\ForEach{$i\in U$}{
		Compute $V_i(\kappa_i,M)$ and an optimal dual solution $(p_i,\mu_i)$ of $\LPi(\kappa_i,M)$.\;
		Set $S_i\gets\emptyset$.\;
	}
	For every $i\in U$, choose any $H_i\in\supp(z_i)$.\;
	\While{there exists $i\in U$ with $p_i(H_i\setminus S_i)>V_i(\kappa_i,M)-\mu_i$}{
		\ForEach{$H\in\supp(z_i)$}{
			Let $X_H$ be the assignment in which player $i$ gets the pair $(H,H)$ and every other player $\ell\in U-\{i\}$ gets the pair $(H_\ell,S_\ell\setminus H)$.\;
		}
		Choose $H^*\in\argmax_{H\in\supp(z_i)}\Phi(X_H)$.\;
		Set $((H_\ell,S_\ell))_{\ell\in U}\gets X_{H^*}$.\;
	}
	Return $B_i=S_i$ for every $i\in U$, and $B_i=\emptyset$ for every $i \in N\setminus U$.
\end{algorithm}

First observe that each local search move is implementable in polynomial time since there are a polynomial number of sets in $\supp(z_i)$, and the potential of any assignment can be computed efficiently.

\begin{claim}\label{claim:potential_polytime}
	The local search terminates in a polynomial number of steps, and upon termination, the allocation $(S_i)_{i \in U}$ satisfies 
\begin{equation}\label{eq:potential_polytime_guarantee}
 v_i(S_i)\ge \alpha _i-V_i(\kappa _i,M)	 \qquad \text{ for all } i \in U.
\end{equation} 
\end{claim}
\begin{proof}
	Let $(H_i,S_i)_{i \in U}$ be a local search assignment.
First, suppose that $p_i(H_i\setminus S_i)\le V_i(\kappa _i,M) - \mu _i$ for all players $i \in U$. Then, for every $i \in U$, we have
\begin{align*}
	v_i(S_i)\ge v_i(H_i)-v_i(H_i\setminus S_i)&\ge \alpha _i - p_i(H_i\setminus S_i)-\mu _i \\ 
	&\ge \alpha _i - V_i(\kappa _i,M).
\end{align*}
Thus, upon termination, the allocation $(S_i)_{i \in U}$ satisfies the guarantees in (\ref{eq:potential_polytime_guarantee}).

Otherwise there exists a player $i \in U$ for which $p_{i}(H_i\setminus S_i)>V_i(\kappa _i,M)-\mu _i = \kappa _i p_i(M)$.
Consider choosing $H$ sampled from $(z_{i,S})_{S \subseteq M}$ and replacing player $i$'s pair $(H_i,S_i)$ with $(H,H)$ and updating the pair of every other player $\ell\in U-\{i\}$ to $(H_\ell,S_\ell\setminus H)$.
Note that since $p_i(H_i\setminus S_i)>V_i(\kappa _i,M)-\mu _i$, we have $a_i^{H_i}(S_i)\le w_i - \frac{w_i\kappa_ip_i(M)}{p_i(H_i )}=w_i-\lambda^{i,H_i}$.
The average gain in player $i$'s proxy value is
\begin{align*}
	\Ex_{H \sim  z_i}[a^H_i(H)+\lambda ^{i,H} - a_i^{H_i}(S_i)-\lambda ^{i,H_i}] \ge \Ex_{H \sim  z_i}[\lambda ^{i,H}]&=\Ex_{H \sim  z_i} \left[w_i \kappa _i\frac{p_i(M)}{p_i(H)}\right] \\ &\ge \frac{w_i \kappa _ip_i(M)}{\mathbb{E}_H[p_i(H)]} \\ &\ge  \frac{1}{n} \\
\end{align*}
Here, the second line uses the convexity of the function $f(x)=\frac{1}{x}$, and the third line uses the fact that the marginals of $H$ are $\le \frac{1}{n}$.

The average loss in the other players' proxy values is
\begin{align*}
	\sum_{\ell \in U-\{i\} }\Ex_{H \sim  z_i} [a_\ell^{H_\ell}(S_\ell \cap H)] \le \frac{1}{n}\sum_{\ell \in U-\{i\} } a_\ell^{H_\ell}(S_\ell) \le \frac{1}{n}\sum_{\ell \in U-\{i\} }w_\ell \le  \frac{1}{n}\left(1-\frac{1}{2n}\right)
\end{align*}

Here, we used the fact that the marginals of $H$ are $\le \frac{1}{n}$, and that $\sum_{\ell\in U-\{i\}}w_\ell\le 1+\frac{1}{2n}-w_i=1+\frac{1}{2n}-\frac{1}{\kappa _i n^2}\le 1-\frac{1}{2n}$, since $\kappa_i\le 1/n$.
Hence the average potential increase is at least $\frac{1}{2n^2}$.
Thus, there always exists a choice of $H \in \supp({z}_i)$ that increases the potential by at least $\frac{1}{2n^2}$.

For any player $i \in U$, since we assume that $\alpha_i > V_i(\kappa_i,M)$, we have $v_i(H)\ge\alpha_i>V_i(\kappa_i,M)$ for every $H \in \supp(z_i)$.
Hence, dual feasibility gives $p_i(H)\ge v_i(H)-\mu_i>V_i(\kappa_i,M)-\mu_i=\kappa_i p_i(M)$. Since $\lambda^{i,H}=\frac{w_i\kappa_i p_i(M)}{p_i(H)}$, we get $0\le\lambda^{i,H}<w_i$.
Moreover, $a_i^H(S)\le a_i^H(H)=w_i$ for every $S\subseteq H$. Hence the potential satisfies $0\le\Phi\le2\sum_{i\in U}w_i\le2+\frac1n$. Since each local search move increases the potential by at least $\frac{1}{2n^2}$, the algorithm terminates after at most $4n^2+2n$ moves.
\end{proof}
\end{proof}

\subsection{Combining everything: Polynomial-time algorithm for maximin share}\label{sec:polytime_combine}

\MMSPolytimeTheorem*

\begin{proof}
Set $\rho = \frac{1}{271}$ and $c=\frac{28}{271}$.
First, observe that $\MMS^{n}_i\le V_{i}(\frac{1}{n},M)$ for all players $i \in N$.
Again, using the singleton preprocessing step, if $v_i(\{j\} )\ge \rho  V_i(\frac{1}{n},M)$ for some $i \in N, j \in M$, we assign item $j$ to player $i$, and recurse on the residual instance $N\gets N-\{i\},M\gets M\setminus \{j\},n\gets n-1$. By standard analysis, over the residual instance we have $v_i(\{j\} )\le \rho V_i(\frac{1}{n},M)$, and it suffices to obtain a constant MMS allocation for the residual instance.

For each player $i$, choose $\kappa _i$ so that $V_i(\kappa _i,M)= cV_i(\frac{1}{n},M)$.\footnote{This can be done by solving the linear program $\min\{ \kappa : \sum_{T \ni j}x_T\le \kappa, \forall j \in M, \sum_{T \subseteq M}x_T\le 1, \sum_{T \subseteq M}v_i(T)x_T\ge cV_i(\frac{1}{n},M), x\ge 0,\kappa \ge 0\}$. This LP can be solved efficiently via the Ellipsoid method, as the separation oracle of its dual reduces to a demand query.}
For $S \subseteq M$, let $f_i(S)=V_i(\kappa _i,S)$ and $g_i(S)=V_i(\frac{1}{n},S)$. By \Cref{claim:lp_subadd}, both $f_i$ and $g_i$ are subadditive.
Moreover, we have $f_i(\{e\} )\le \kappa _iv^i_{\max}\le \frac{1}{n}v^i_{\max}$ and similarly, $g_i(\{e\} )\le \frac{1}{n}v^i_{\max}$.

We split the item set $M$ into two parts $M_1,M_2$ uniformly at random.
Let $\theta  = \frac{\sqrt{5}-1}{2}$.
Using \Cref{lem:subadd_conc}, setting $t=n+1$, we have that $f_i(M_1)<  \frac{f_i(M)-v^i_{\max}}{3}$ with probability $\le \theta ^{n+1}$, and the same holds for $g_i(M_1),g_i(M_2)$.
By a union bound, we have that $f_i(M_1)\ge \frac{f_i(M)-v^i_{\max}}{3}$ and $g_i(M_2)\ge \frac{g_i(M)-v^i_{\max}}{3}$, for all $i \in N$, with probability $\ge 1- 2n \theta ^{n+1} \ge 1-4\theta^3=9-4\sqrt{5}>0.05$.
Let $\Gamma $ denote the event that $V_i(\kappa _i,M_1)\ge \frac{V_i(\kappa _i,M)-v^i_{\max}}{3}$ and $V_i(1/n,M_2)\ge \frac{V_i(1/n,M)-v^i_{\max}}{3}$ for all $i \in N$.
By the above, we have $\Pr[\Gamma ]> 0.05$.

Let $x_i$ be the optimal primal solution for $\LPi(\kappa _i,M_1)$.
Furthermore, let $\tau _i=\frac{1}{3} V_{i}(\kappa_i,M_1)-v^i_{\max}$.
Using \Cref{claim:set-splitting}, we can convert the primal solution $x_i$ into a distribution $z_i$ for which $v_i(T)\ge \tau _i$ for all $T \in \supp(z_i)$, and $\Pr_{T \sim z_i}[e \in T]\le \kappa _i$ for all $e \in M_1$.
Running the polynomial time algorithm in \Cref{lem:first_alloc_polytime} on this distribution $z$ over the item set $M_1$ gives an allocation $(A_1,\ldots,A_n)$, where if we let $U$ be the set of players for which $v_i(A_i)<\frac{1}{2}\tau _i$, we have $\mathbb{E}[\sum_{i \in U}\frac{1}{\kappa _i} ]\le n^2$. 
Repeatedly run this algorithm until we obtain an allocation satisfying $\sum_{i \in U}\frac{1}{\kappa _i}\le n^2(1+\frac{1}{2n})$. 
By Markov's inequality, with probability $\ge 1- (1+\frac{1}{2n})^{-1}$, we have that $\sum_{i \in U}\frac{1}{\kappa _i}\le n^2(1+\frac{1}{2n})$. Thus, we need to run the algorithm of \Cref{lem:first_alloc_polytime} at most $2n+1$ times in expectation.

Now, for every player $i \in U$, let $\widehat{x}_i$ denote the optimal primal solution of $\LPi(\frac{1}{n},M_2)$.
Set $\alpha  _i=\frac{1}{3} V_{i}(\frac{1}{n},M_2)-v^i_{\max}$.
Using \Cref{claim:set-splitting}, we can convert the primal solution $\widehat{x}_i$ into a distribution $\widehat{z}_i$ for which $v_i(T)\ge \alpha  _i$ for all $T \in \supp(\widehat{z}_i)$, and $\Pr_{T \sim \widehat{z}_i}[e \in T]\le  \frac{1}{n}$ for all $e \in M_2$.
Now, running the algorithm in \Cref{lem:second_alloc_polytime} over the set of players $U$ and set of items $M_2$, we obtain an allocation $(B_i)_{i \in U}$ to the players in $U$, where $B_i \subseteq M_2$ for every $i \in U$, with the guarantee that $v_i(B_i)\ge \alpha _i - V_i(\kappa _i,M_2)$ for all $i \in U$.
Return the allocation $(Q_i)_{i \in N}:=(A_i)_{i \in N-U} \cup (B_i)_{i \in U}$.
Since $A_i \subseteq M_1$ for all $i \in N-U$, and $B_i \subseteq M_2$ for all $i \in U$, it follows that $(Q_i)_{i \in N}$ forms a collection of pairwise disjoint sets.

Conditioned on $\Gamma $, for every $i \in N-U$, we have 
\begin{align*}
v_i(Q_i)&\ge \frac{\tau_i}{2}
=\frac{1}{6}V_i(\kappa_i,M_1)-\frac{1}{2}v^i_{\max}\\
&\ge \frac{1}{18}V_i(\kappa_i,M)-\frac{5}{9}v^i_{\max}\\
&\ge \left(\frac{c}{18}-\frac{5\rho}{9}\right)V_i(\tfrac{1}{n},M)\\
&=\frac{1}{271}V_i(\tfrac{1}{n},M)
\ge\frac{1}{271}\MMS_i^n.
\end{align*}
Here, we used the concentration bound on $f_i(M_1)$, the bound $v^i_{\max}\le\rho V_i(\frac{1}{n},M)$, and the choice of $\kappa _i$.
And for every $i \in U$, we have 
\begin{align*}
v_i(Q_i)&\ge \alpha_i-V_i(\kappa_i,M_2)\\
&=\frac{1}{3}V_i(\tfrac{1}{n},M_2)-v^i_{\max}-V_i(\kappa_i,M_2)\\
&\ge \frac{1}{9}V_i(\tfrac{1}{n},M)-\frac{10}{9}v^i_{\max}-V_i(\kappa_i,M)\\
&\ge \left(\frac{1}{9}-\frac{10\rho}{9}-c\right)V_i(\tfrac{1}{n},M)\\
&=\frac{1}{271}V_i(\tfrac{1}{n},M)
\ge\frac{1 }{271}\MMS_i^n.
\end{align*}
Here, we additionally used the concentration bound on $g_i(M_2)$ and monotonicity, which gives $V_i(\kappa_i,M_2)\le V_i(\kappa_i,M)$.
Thus, $(Q_i)_{i \in N}$ is a $\frac{1 }{271}$-approximate MMS allocation, conditioned on $\Gamma $.

We may repeat the initial random partitioning into $M_1,M_2$ until we get an outcome under which $\Gamma $ holds. Since $\Pr[\Gamma ]>0.05$, we need to do this a constant number of times in expectation. Once $\Gamma $ holds, returning the corresponding allocation $(Q_i)_{i \in N}$ gives us the desired $\frac{1}{271}$-MMS allocation.
\end{proof}

\textbf{Remark.}
Using a standard reduction, one can also get an algorithm that runs in polynomial time with probability 1, and outputs an $O(1)$-MMS allocation with a constant probability.
\Cref{thm:MMS_polytime} gives an algorithm with expected running time polynomial in $n,m$. Say this run time bound is $T$.
We run the algorithm and return `fail' if it does not terminate within $2T$ steps. By Markov's inequality, the probability of failure is at most $\frac{1}{2}$. Conditioned on this process not failing, the algorithm will return an allocation $(Q_i)_{i \in N}$ that is $O(1)$-MMS.
Furthermore, this can be repeated multiple times to get an algorithm with polynomial running time and exponentially high success probability.


\bibliographystyle{alpha}
\bibliography{refs}

\appendix

\section{Fixed point proof}\label{sec:fixed_point_appendix}

In this section, we prove \Cref{claim:mms_fixed_point_existence}.
The proof of this claim is analogous to the proof of Claim B.3 in \cite{macrury2026efficient}, which used Brouwer's fixed point theorem. The proof on \cite{macrury2026efficient} involved the use of a slightly more complicated mirroring protocol, which is made to work with a finite space of bids.
Note that the mirroring protocol that we defined in \Cref{sec:first_alloc_existence} uses the infinite space of bids $\mathbb{Z}^M_+$.
ChatGPT suggested using Schauder's fixed point theorem instead, which is an extension of Brouwer's fixed point theorem that can work with infinite dimensional vector spaces, and thus can accomodate an infinite space of bids.
This gives a slightly simpler proof than that of Claim B.3 in \cite{macrury2026efficient}, and we present this proof here.

\begin{theorem}[Schauder's Fixed Point Theorem]\label{thm:schauder}
	Let $K$ be a non-empty compact convex subset of a normed vector space $V$. Every continuous map $f:K\to K$ has a fixed point $x=f(x)$.
\end{theorem}

\MMSFixedPointClaim*

\begin{proof}
	Let $\ell_1(\mathbb{Z}^m_+)$ be the infinite-dimensional vector space with a coordinate for each vector in $\mathbb{Z}^m_+$. We equip $\ell_1(\mathbb{Z}^m_+)$ with the $\ell_1$-norm $\|z\|_1=\sum_{b\in \mathbb{Z}_+^m}|z_b|$.
	We will first embed a distribution $\mathcal{B}$, over vectors in $\mathbb{Z}_+^m$, into a vector $z \in \ell_1(\mathbb{Z}^m_+)$ by setting $z_b$ to $\Pr_{d \sim \mathcal{B}}[d=b]$ for every $b \in \mathbb{Z}^m_+$.
	For each $b\in \mathbb{Z}_+^m$, we set $z_b$ to be the probability that we obtain the vector $b$ when sampling from $\mathcal{B}$, and define $z=(z_b)_{b\in \mathbb{Z}_+^m}$ to be the representation of $\mathcal{B}$.
	Now we observe that every item budget constraint $\mathbb{E}_{b\sim\mathcal{B}}[b_j]\le B/n$ is a linear constraint in $z$.
	Thus, the set of distributions for agent $i$ can be represented as the set
	\[
	P=\left\{z\in \ell_1(\mathbb{Z}_+^m):z_b\ge0\text{ for all }b\in \mathbb{Z}_+^m,\quad
	\sum_{b\in \mathbb{Z}_+^m}z_b=1,\quad
	\sum_{b\in \mathbb{Z}_+^m}b_jz_b\le\frac{B}{n}\text{ for all }j\in[m]\right\}.
	\]
	This set is convex. It is also non-empty as it contains the distribution concentrated on the all-zero vector. One can show that $P$ is compact.

	\begin{subclaim}\label{subclaim:compact}
		$P$ is compact.
	\end{subclaim}

	Let $K:=P^N$. Each point in $K$ represents a family of distributions, one for each player in $N$. Since $P$ is non-empty, convex and compact, it follows that $K$ is also non-empty, convex and compact in the space $(\ell_1(\mathbb{Z}_+^m))^N$.

	Now we define the function $f:K\to K$ on which we will apply Schauder's theorem.
	Given a point $z=(z_i)_{i\in N}\in K$, let $\mathcal{B}_i$ be the distribution represented by $z_i$, for every $i\in N$.
	We define $f(z)$ to be the representation of the distributions $({\mathcal{M}}_i(\mathcal{B}_{-i}))_{i\in N}$.
	To verify that $f(z)\in K$, recall that the sampling distribution $x_i$ satisfies $\Pr_{T\sim x_i}[j\in T]\le\kappa_i$. 
	By independence of $T$ and the sampled bids, for every $i\in N$ and $j\in[m]$,
	\begin{align*}
	\mathbb{E}_{b_i\sim\mathcal{M}_i(\mathcal{B}_{-i})}[b_{ij}]
	&\le\kappa_i\left(1+\sum_{k\in N-\{i\}}\sum_{\ell\in[d_i]}\mathbb{E}_{b_k^\ell\sim\mathcal{B}_k}[b_{kj}^\ell]\right) \\
	&\le\kappa_i+\kappa_i d_i(n-1)\frac{B}{n} \\
	&\le\kappa_i+\frac{B}{n}-\frac{B}{n^2}
	\le\frac{B}{n}.
	\end{align*}
	Here we use $d_i\kappa_i\le1/n$ and $B\ge n^2\max_i\kappa_i$. 
	Hence the output is a distribution on $\mathbb{Z}_+^m$ satisfying the same item budget constraints, so $f(z)\in K$.
	One can show that $f$ is continuous.

	\begin{subclaim}\label{subclaim:continuous}
		$f$ is continuous on $K$.
	\end{subclaim}

	Thus, we have shown that $K$ is convex compact and non-empty, and that $f$ is continuous.
	By \Cref{thm:schauder}, there exists a fixed point $f(z)=z$. The distributions represented by this point satisfy $\mathcal{B}_i\overset{d}{=}\mathcal{M}_i(\mathcal{B}_{-i})$ for every $i\in N$, and $\mathbb{E}_{b_i\sim\mathcal{B}_i}[b_{ij}]\le B/n$ for every $i\in N$ and $j\in[m]$. This proves \Cref{claim:mms_fixed_point_existence}.
	It remains to prove the subclaims.

	\begin{proof}[Proof of \Cref{subclaim:compact}]
	For an integer $R\ge0$, let $E_R=\{0,\ldots,R\}^m$.
	For every $z\in P$, by a union bound and Markov's inequality, we have
	\begin{equation}\label{eq:bid_tail_bound}
	\begin{aligned}
	\sum_{b\notin E_R}z_b
	&=\Pr_{b\sim z}[b_j>R\text{ for some }j\in M]\\
	&\le\sum_{j=1}^m\Pr_{b\sim z}[b_j>R]\\
	&\le\frac{1}{R+1}\sum_{j=1}^m\mathbb{E}_{b\sim z}[b_j]
	\le\frac{mB}{n(R+1)}.
	\end{aligned}
	\end{equation}

	Consider any sequence $z^{(1)},z^{(2)},\ldots$ of points in $P$.
	Since $\mathbb{Z}_+^m$ is countable, we can enumerate its elements as $b^1,b^2,\ldots$.
	Since each coordinate lies in $[0,1]$, we can take a subsequence along which the coordinate $b^1$ converges, then a subsequence of this subsequence along which the coordinate $b^2$ converges, and so on.
	Taking the $k$-th term of the $k$-th subsequence gives a subsequence $z^{(r_1)},z^{(r_2)},\ldots$ such that
	\[
	\lim_{k\to\infty}z_b^{(r_k)}=z_b
	\qquad\text{for every }b\in\mathbb{Z}_+^m.
	\]

	First, we show that $z\in P$. Clearly, $z_b\ge0$ for every $b$. Moreover, since $E_R$ is finite,
	\[
	1-\frac{mB}{n(R+1)}
	\le\sum_{b\in E_R}z_b
	=\lim_{k\to\infty}\sum_{b\in E_R}z_b^{(r_k)}
	\le1,
	\]
	and for every $j\in[m]$,
	\[
	\sum_{b\in E_R}b_jz_b
	=\lim_{k\to\infty}\sum_{b\in E_R}b_jz_b^{(r_k)}
	\le\frac{B}{n}.
	\]
	Taking $R\to\infty$ in both inequalities gives $\sum_{b \in \mathbb{Z}^m_+} z_b=1$ and $\sum_{b \in \mathbb{Z}^m_+}b_jz_b\le \frac{B}{n}$. That is, we have $z\in P$.
	Now observe that
	\begin{align*}
	\|z^{(r_k)}-z\|_1
	&\le\sum_{b\in E_R}|z_b^{(r_k)}-z_b|+\sum_{b\notin E_R}(z_b^{(r_k)}+z_b)\\
	&\le\sum_{b\in E_R}|z_b^{(r_k)}-z_b|+\frac{2mB}{n(R+1)}.
	\end{align*}
	Since $E_R$ is finite, taking $k\to\infty$ gives
	\[
	\limsup_{k\to\infty}\|z^{(r_k)}-z\|_1\le\frac{2mB}{n(R+1)}.
	\]
	As this holds for every $R$, we have $z^{(r_k)}\to z$ in the $\ell_1$-norm. Thus, $P$ is compact.
	\end{proof}

	\begin{proof}[Proof of \Cref{subclaim:continuous}]
	Given $i\in N$, $T\subseteq[m]$, and bids $b_k^1,\ldots,b_k^{d_i}\in \mathbb{Z}_+^m$ for every $k\in N-\{i\}$, write $\mathbf{b}=(b_k^\ell)_{k\in N-\{i\},\ell\in[d_i]}$ and define $q_i^T(\mathbf{b})\in \mathbb{Z}_+^m$ by
	\[
	q_{ij}^T(\mathbf{b})=
	\begin{cases}
	1+\max_{k\in N-\{i\}}\max_{\ell\in[d_i]}b_{kj}^\ell & \text{if }j\in T,\\
	0 & \text{otherwise}.
	\end{cases}
	\]
	In other words, $q_i^T(\mathbf{b})$ is the vector produced by player $i$'s mirroring protocol when the sampled set is $T$ and the samples of the other players are given by $\mathbf{b}$.
	Given this, the coordinates of $f(z)$ are exactly given by
	\[
	f_{i,q}(z)=\sum_{T\subseteq[m]}x_{i,T}
	\sum_{\substack{\mathbf{b}\in (\mathbb{Z}_+^m)^{(N-\{i\})\times[d_i]}\\q_i^T(\mathbf{b})=q}}
	\prod_{\substack{k\in N-\{i\}\\\ell\in[d_i]}}z_{k,b_k^\ell}
	\qquad\text{for every }q\in \mathbb{Z}_+^m.
	\]
	Recall that $E_R=\{0,\ldots,R\}^m$, and put $a_R=mB/(n(R+1))$. By~\eqref{eq:bid_tail_bound}, for every $z\in K$ and $k\in N$, we have that $\sum_{b\notin E_R}z_{k,b}\le a_R$.

	For $R \in \mathbb{Z}_+$, define $f^{(R)}$ by retaining only the terms in which every sampled bid belongs to $E_R$:
	\[
	f^{(R)}_{i,q}(z)=\sum_{T\subseteq[m]}x_{i,T}
	\sum_{\substack{\mathbf{b}\in E_R^{(N-\{i\})\times[d_i]}\\q_i^T(\mathbf{b})=q}}
	\prod_{\substack{k\in N-\{i\}\\\ell\in[d_i]}}z_{k,b_k^\ell}
	\qquad\text{for every }q\in\mathbb{Z}_+^m.
	\]
	This is a finite sum, and $f_i^{(R)}(z)$ is supported on $E_{R+1}$. Thus, $f^{(R)}$ is a finite-dimensional polynomial in the coordinates $(z_{k,b})_{k\in N,b\in E_R}$.

	Note that $\|f_i(z)-f_i^{(R)}(z)\|_1$ is precisely the probability that one of the samples $(b^\ell_k)_{k \in N-\{i\},\ell\in [d_i] }$ lies outside $E_R$. Hence, by a union bound, we have,
	\begin{align*}
	\|f_i(z)-f_i^{(R)}(z)\|_1
	&\le d_i\sum_{k\in N-\{i\}}\sum_{b\notin E_R}z_{k,b}
	\le d_i(n-1) a_R.
	\end{align*}
	Summing over the players, we obtain $\|f(z)-f^{(R)}(z)\|\le a_R (n-1) \sum_{i \in N}d_i$ for every $z \in K$.

	Now fix $\epsilon>0$, and choose $R$ sufficiently large that $a_R(n-1) \sum_{i \in N}d_i <\epsilon/4$.
	Note that $f^{(R)}$ is continuous because it is a polynomial.
	So there exists $\delta>0$ such that, for every $z,z'\in K$ with $\|z-z'\|<\delta$, we have $\|f^{(R)}(z)-f^{(R)}(z')\|<\epsilon/2$.
	Consequently,
	\begin{align*}
	\|f(z)-f(z')\|
	&\le\|f(z)-f^{(R)}(z)\|+\|f^{(R)}(z)-f^{(R)}(z')\|+\|f^{(R)}(z')-f(z')\| \\
	&<2a_R(n-1) \sum_{i \in N}d_i+\epsilon/2<\epsilon.
	\end{align*}
	Thus, $f$ is continuous on $K$.
	\end{proof}
\end{proof}

\section{Subadditive Concentration}\label{sec:subadd_conc}

In this section, we will prove the following subadditive concentration inequality.
We say that a set family $\mathcal{F} \subseteq 2^M$ is three-wise $t$-intersecting if $|A_1\cap A_2\cap A_3|\ge  t$ for every $A_1,A_2,A_3 \in \mathcal{F}$, with repetitions allowed.
Let $\theta = \left(\frac{\sqrt{5}-1}{2}\right)$.
By Lemmas 1 and 2 in \cite{tokushige2023maximum}, we have the following.

\begin{lemma}\cite{tokushige2023maximum}\label{lem:intersecting_family_bound}
	Suppose that $\mathcal{F}$ is three-wise $t$-intersecting for some $t\ge 1$. Then, \[ \frac{|\mathcal{F}|}{2^{|M|}} \le \theta ^t. \] 
\end{lemma}

From this, we get a concentration inequality for subadditive functions.

\SubadditiveConcentrationLemma*
\begin{proof}
	Let $h = \frac{f(M)-(t-1)\delta }{3}$, and define $\mathcal{F}=\{A \subseteq M: f(M\setminus A)<h\}$.
	We claim that $\mathcal{F}$ is three-wise $t$-intersecting. Suppose for contradiction that there exist $A_1,A_2,A_3 \in \mathcal{F}$ such that $|A_1\cap A_2\cap A_3|\le t-1$.
	Then $(M\setminus A_1) \cup (M\setminus A_2)\cup (M\setminus A_3) \cup (A_1\cap A_2\cap A_3)=M$. By subadditivity, we have \[ f(M)\le f(M\setminus A_1)+f(M\setminus A_2)+f(M\setminus A_3)+f(A_1\cap A_2\cap A_3) < 3 h + (t-1)\delta =f(M) \]
	which is a contradiction.
	Hence $\mathcal{F}$ is three-wise $t$-intersecting.
	By \Cref{lem:intersecting_family_bound}, it follows that 
	\[ \Pr\left[f(R)<\frac{f(M)-(t-1)\delta}{3}\right] = \frac{|\mathcal{F}|}{2^{|M|}} \le \theta ^t. \] 
\end{proof}

We remark that the proof above can be viewed as a general reduction from subadditive concentration inequalities to bounds on the cardinality of $q$-wise $t$-intersecting set families.
Specifically, we have that $\Pr[f(R)< \frac{f(M)-(t-1)\delta }{q} ] \le \frac{Z^{q,t}}{2^m}$, where $Z^{q,t}$ is the best upper bound one can obtain on the size of $q$-wise $t$-intersecting set families.

\section{Other Missing Proofs}\label{sec:missing_proofs}

\LPSubaddClaim*

\begin{proof}
	By monotonicity, we may assume without loss of generality, that $S,T$ are disjoint.
	Let $x$ be the optimal solution to $\LPi(\kappa ,S\cup T)$.
	Consider the vector $x^1 \in \mathbb{R}_+^{2^S}$ where $x^1_A = \sum_{B \subseteq T}x_{A \cup B}$ for all $A \subseteq S$.
	And similarly, consider the vector $x^2 \in \mathbb{R}_+^{2^T}$ where $x^2_B = \sum_{A \subseteq S}x_{A \cup B}$ for all $B \subseteq T$.
	Observe that $\sum_{A \subseteq S}x^1_A = \sum_{A \subseteq S}\sum_{B \subseteq T}x_{A\cup B} = \sum_{Q \subseteq S\cup T}x_Q \le 1$.
	Moreover, for any $e \in S$, we have $\sum_{A \subseteq S : e \in A}x^1_A = \sum_{A \subseteq S : e \in  A}\sum_{B \subseteq T}x_{A \cup B} = \sum_{Q \subseteq S\cup T:e \in Q}x_Q \le \kappa $.
	Thus $x^1$ is feasible for $\LPi(\kappa ,S)$. By a similar proof, $x^2$ is feasible for $\LPi(\kappa ,T)$.
	This implies that $V_{i}(\kappa ,S\cup T) = \sum_{Q \subseteq S\cup T}v(Q)x_Q \le \sum_{Q \subseteq S\cup T}(v(Q \cap S)+v(Q\cap T))x_Q = \sum_{A \subseteq S}v(A)\sum_{B \subseteq T}x_{A \cup B} + \sum_{B \subseteq T}v(B)\sum_{A \subseteq S}x_{A \cup B} = \sum_{A \subseteq S}v(A)x^1_A + \sum_{B \subseteq T}v(B)x^2_B \le V_{i}(\kappa ,S)+V_{i}(\kappa ,T)$.

	Another proof goes via the duals.
	Let $(p^1,\mu_1)$ and $(p^2,\mu_2)$ be the optimal dual solutions for $\LPi(\kappa ,S)$ and $\LPi(\kappa ,T)$ respectively.
	Now consider the solution $(p,\mu )$ where $\mu =\mu_1+\mu _2$ and $p_e = p^1_e$ if $e\in S$ and $p_e = p^2_e$ if $e \in T$.
	Then $\kappa p(S\cup T)+\mu  = \kappa p(S)+\mu _1 + \kappa p(T)+\mu _2 = V_{i}(\kappa ,S)+V_{i}(\kappa ,T)$.
	Moreover, for all $Q \subseteq S\cup T$, we have $p(Q)+\mu = p(Q\cap S)+\mu_1+p(Q\cap T)+\mu_2 \ge v(Q \cap S)+v(Q \cap T)\ge v(Q)$.
	So $(p,\mu )$ is feasible for $\LPi(\kappa ,S\cup T)$, proving the claim.
\end{proof}

\SetSplittingLemma*

\begin{proof}
	Let $\mathcal{F} = \{S \subseteq M: v(S) \ge \frac{1}{3}\mu\}$.
	For every set $S \in \mathcal{F}\cap \supp(x)$, we do the following: 
 Let $k_{S} = \left\lfloor \frac{3v(S)}{\mu} \right\rfloor$.
 Split $S$ into sets $S_1,\ldots,S_{k_{S}}$ such that for all $\ell\in [k_S]$ we have $v(S_\ell)\ge \frac{1}{3}\mu-v_{\max}$.
 This is always possible due to subadditivity. 
 For each such set $S_\ell$, remove some items if necessary to ensure that its value is at most $\mu$. 
 This results in a set $S'_\ell$ such that $\mu\ge v(S_\ell')\ge \frac{1}{3}\mu-v_{\max}$.
 Set $x'_T = \sum_{S \in \mathcal{F}:\exists \ell:S'_\ell=T}x_S$ and set $\widehat{x}_T = \frac{x'_T}{\sum_{S \subseteq M}x'_S}$ for all $T \subseteq M$.
 
 Note that $\sum_{S \subseteq M}\widehat{x}_S = 1$ holds due to the normalization. Hence, it remains to show that for every $j \in M$, we have $\Pr_{S \sim \widehat{x}}[j \in S] \le \kappa$. We have 
 $$\begin{aligned}
         \sum_{S \in \mathcal{F}}v(S)x_S = \mu-\sum_{S \not\in \mathcal{F}}v(S)x_S \ge \mu-\frac{1}{3}\mu = \frac{2}{3}\mu.
     \end{aligned}$$ 
	 Now we have,
	 $$\begin{aligned}
         \sum_{S \subseteq M}x'_S = \sum_{S \in \mathcal{F}}k_S {x}_S = \sum_{S \in \mathcal{F}} \left\lfloor \frac{3v(S)}{\mu} \right\rfloor {x}_S \ge \frac{3}{2}\sum_{S \in \mathcal{F}} \frac{v(S)x_S}{\mu} \ge 1,
     \end{aligned}$$ 
	 where we used the fact that $3v(S)/\mu\ge 1$ for $S \in \mathcal{F}$. 
	 From this, it follows that for every $j \in M$ we have, $$\Pr_{S \sim \widehat{x}}[j \in S]=\sum_{S : j \in S}\widehat{x}_S = \frac{\sum_{S : j \in S}x'_S}{\sum_{S \subseteq M}x'_S} \le \sum_{S : j \in S}x'_S \le \sum_{S : j \in S} x_S \le \kappa.$$
\end{proof}

\end{document}